\ifdefined\XeTeXversion\else\ifdefined\pdfoutput\pdfoutput=1\fi\fi
\documentclass[a4paper,fleqn]{cas-sc}

\usepackage[authoryear]{natbib}
\usepackage{gensymb}
\usepackage{xurl}
\usepackage{pdfpages}
\graphicspath{{figures/}}
\AtBeginDocument{}

\begin{document}
\let\WriteBookmarks\relax
\def\floatpagepagefraction{1}
\def\textpagefraction{.001}

\shorttitle{Compound wind and solar resource droughts across Aotearoa New Zealand}
\shortauthors{N. Rampal et~al.}

\title[mode=title]{High-resolution climatology of compound wind and solar resource droughts across Aotearoa New Zealand}

\author[1]{Neelesh Rampal}
\cormark[1]
\ead{neelesh.rampal@earthsciences.nz}
\author[1]{Jono Conway}
\author[1]{Nava Fedaeff}
\author[1]{Amir A. S. Pirooz}
\author[1]{Tristan Meyers}
\author[1]{Peter B. Gibson}
\author[2,3]{Doug Richardson}
\author[1]{Alexander Geddes}
\author[1]{Joshu Mountjoy}

\affiliation[1]{organization={Earth Sciences New Zealand}, country={New Zealand}}
\affiliation[2]{organization={ARC Centre of Excellence for 21st Century Weather, University of New South Wales}, city={Sydney}, country={Australia}}
\affiliation[3]{organization={Climate Change Research Centre, University of New South Wales}, city={Sydney}, country={Australia}}

\cortext[1]{Corresponding author.}

\begin{abstract}
To meet its legislated net-zero emissions target, Aotearoa New Zealand will need to significantly expand wind and solar generation. However, greater reliance on these resources increases exposure to resource droughts, when wind speed, solar irradiance, or both are low. We examine the frequency, intensity, duration and spatial extent of daily wind, solar and compound droughts across New Zealand using a convection-permitting, 1.5-km regional atmospheric reanalysis. Regions with frequent solar droughts generally experience fewer wind droughts, with wind droughts most frequent in the central North Island and solar droughts in the southernmost part of the South Island. Widespread wind droughts occur year-round, typically under high surface pressure with cooler temperatures and below-normal rainfall, and are usually short-lived. Widespread solar droughts occur most frequently in winter, typically under low surface pressure centred west of New Zealand with warmer, wetter conditions; they usually last around five days but can persist for weeks. Widespread compound droughts are comparatively rare, occurring mainly in winter under high surface pressure centred south of the country with easterly flow, and almost never affect all regions simultaneously. Daily wind anomalies are weakly correlated between northern and southern New Zealand, solar anomalies are weakly anticorrelated between the eastern North Island and southern South Island, and northern and southern regions infrequently share droughts. Overall, siting new wind and solar farms across complementary regions can reduce exposure to simultaneous droughts, while long-duration storage and flexible supply and demand will help maintain electricity supply during widespread winter solar droughts.
\end{abstract}


\let\printorcid\relax
\maketitle

\section{Introduction}

New Zealand has a legislated target of net-zero greenhouse gas emissions, excluding biogenic methane, by 2050. Although electricity generation is already highly renewable, with renewables supplying 88.5\% of electricity generation in 2025, they accounted for 47.7\% of total primary energy supply \citep{mbie2026energy}. Meeting the net-zero target will therefore require substantial additional renewable electricity generation to support the electrification of transport, industrial heat, and other sectors. Hydroelectricity currently provides much of New Zealand's renewable electricity (54.6\% in 2025), supported by geothermal generation (21.8\%). Onshore wind supplied 8.6\% of electricity in 2025, while utility solar photovoltaics remain a smaller but rapidly growing source, at 2.2\% of generation and up 66\% on 2024 \citep{mbie2026energy}. Unlike geothermal generation, hydro, wind and solar generation depend directly on the weather. Wind and solar vary on shorter timescales than hydro, which is buffered by reservoir storage in many instances. With wind and solar capacity expanding rapidly, understanding how weather and climate variability affect their availability across spatial and temporal scales will become increasingly important \citep{poletti2021understanding,pimentelpincelli2025scaling}.
The implications of weather variability are already evident in New Zealand's hydroelectric system, where prolonged periods of low inflow to key hydro lakes can constrain electricity supply. Expanding wind and solar generation can diversify supply and help conserve stored water when wind and solar resources are abundant, while also increasing the system's exposure to periods of weak winds or low solar radiation. Electricity-system resilience therefore depends on both average resource availability and the timing and duration of low-resource periods, particularly when they coincide across technologies and regions.

The location of renewable generation matters in New Zealand because weather conditions and electricity demand vary across the country. Much of New Zealand's hydroelectricity is generated in the South Island, while demand is greater in the more populous North Island, requiring significant transfer of electricity through the national grid. Wind generation is more widely distributed, and proposed wind and solar developments span both islands \citep{poletti2021understanding}. Siting these developments in regions with different weather patterns can reduce variability in total generation, as favourable conditions in one region may offset weak winds or low solar radiation elsewhere \citep{gibson2015regional,jurasz2020review}. This geographic diversity is particularly valuable during renewable energy droughts, when wind or solar resources remain unusually low for a sustained period. A compound wind and solar drought, often termed a \emph{dunkelflaute}, occurs when both resources are low at the same time \citep{li2021dunkelflaute,richardson2023}. When several regions experience such an event simultaneously, reliance on stored water in hydro lakes and other sources of flexibility can increase. Identifying where wind and solar droughts coincide, and which regions are rarely affected at the same time, can help determine where new developments would complement existing generation.

Internationally, many studies have examined the frequency, duration and severity of renewable energy droughts, as well as how often shortages coincide across regions, although definitions of drought vary. For example, \citet{bracken2024} examined compound droughts across 15 regions of the contiguous United States, defining them as periods when wind and solar generation both fell below their respective 10th-percentile thresholds for that time of year. \citet{otero2022} examined periods of low combined wind and solar generation or high residual demand (demand minus wind and solar generation) across 27 European countries. \citet{li2024} identified droughts across China when wind or solar capacity factors fell well below their local averages for the season and time of day. Accounting for seasonality is particularly important for solar droughts, as short winter days can bring solar generation below a year-round threshold even when generation is typical for the season.

The extent to which geographic diversity can offset a renewable energy drought depends on how many regions experience shortages at the same time \citep{rinaldi2021wind, van2025meteorological}. Across 11 countries surrounding the North and Baltic Seas, \citet{li2021dunkelflaute} found that periods of low wind and solar generation often coincided in neighbouring countries but rarely affected all 11 at once. In North America, \citet{wilczak2024droughts} found that combining wind generation in the central United States with solar generation in the southwest could lessen nationwide shortfalls. In Australia, \citet{richardson2023} found that compound wind and solar droughts were most widespread in winter, affecting at least five renewable energy zones simultaneously on approximately 10\% of winter days. As Australia's reliance on wind and solar generation increases, the risk of electricity shortfalls is expected to be greatest in early winter, when high electricity demand and low solar generation can coincide with prolonged periods of low wind generation \citep{richardson2026residual}.

In New Zealand, wind generation in the lead-up to winter can help conserve water in hydro lakes to meet peak winter electricity demand. This is particularly important in dry years, when below-average inflows limit the water available for hydroelectric generation. However, across 44 existing and proposed wind farm sites, \citet{poletti2021understanding} found that simulated wind generation also tended to be lower in years with low pre-winter hydro inflows, limiting the extent to which wind alone can offset dry-year electricity shortfalls. Less is known about which regions still have wind or solar resources available when others experience drought, how long a drought can affect several regions at once. These questions matter for siting new generation and for managing the periods of low wind and solar generation identified by New Zealand's Electricity Authority \citep{ea2026dunkelflaute}.

In this study, we assess the frequency, duration and spatial extent of wind, solar and compound wind--solar droughts across New Zealand using the New Zealand Regional Reanalysis (NZRA), a convection-permitting atmospheric regional reanalysis covering 1990--2018 with a horizontal grid spacing of 1.5~km \citep{pirooz2023}. This resolution allows us to examine how local terrain and coastlines shape resource availability within each reporting region.

We address two questions:
\begin{itemize}
    \item How do wind and solar resource availability and the frequency and duration of wind, solar and compound droughts vary across New Zealand, and to what extent do these droughts coincide across regions?
    \item Which regions experience low wind or solar availability at the same time, and where could new generation complement the existing fleet?
\end{itemize}
Our results have important implications for planning New Zealand's electricity system as wind and solar capacity grows. They show where the system is most exposed to resource droughts today and where future generation could be sited to maximise output and reduce supply risk, and they provide a high-resolution baseline for future power-system studies.

\section{Data and methods}

\subsection{The New Zealand Reanalysis (NZRA)}

This study uses the 1.5-km New Zealand ReAnalysis (NZRA), a convection-permitting regional atmospheric reanalysis and, to date, the country's highest-resolution reanalysis \citep{pirooz2023}, to assess wind and solar resource availability and renewable-resource droughts across Aotearoa New Zealand from 1990 to 2018. It has a rotated-pole horizontal grid spacing of 0.0135$\degree$ $\times$ 0.0135$\degree$ (approximately 1.5 km), with output available at 30-minute intervals from January 1990 to February 2019. The regional model uses the mid-latitude Regional Atmosphere and Land 2 configuration (RAL2-M) of the Met Office Unified Model. Unlike its driving model Bureau of Meteorology Atmospheric high-resolution Regional Reanalysis for Australia (BARRA-R), NZRA does not use a convection parametrisation scheme and instead relies on the model dynamics to represent convective motions; at 1.5 km, convection is permitted but is not fully resolved. NZRA is a downscaling-only system and does not perform its own data assimilation. Instead, it is reinitialised at 00, 06, 12 and 18 UTC from BARRA-R, an approximately 12 km reanalysis that does assimilate New Zealand observations. Each nine-hour hindcast discards its first three hours as spin-up and retains the following six hours, with lateral boundary conditions supplied at 30-minute intervals. NZRA is nested within BARRA-R, which is itself forced by the European Centre for Medium-Range Weather Forecasts (ECMWF) interim reanalysis (ERA-Interim) \citep{dee2011era}. While global reanalyses such as the fifth-generation ECMWF atmospheric reanalysis (ERA5) \citep{hersbach2020} provide a longer record, their coarser grids do not fully resolve the ridges, valleys and coastlines that shape winds at individual infrastructure sites. Comparisons over New Zealand show the importance of resolving terrain for wind and rainfall \citep{campbell2024comparison}. NZRA better represents strong winds over exposed terrain and improves estimates of near-surface temperature and precipitation in several regions \citep{safaeipirooz2022reanalysis,pirooz2023}. The related 1.5-km BARRA-C system shows similar improvements over complex terrain and along Australian coastlines \citep{su2021barra}.

We compared NZRA with the Virtual Climate Station Network (VCSN), a gridded observational dataset that provides daily averaged fields of several key surface climate variables across New Zealand, to evaluate whether NZRA is consistent with observations. The VCSN interpolates daily station observations onto an approximately 5-km grid using thin-plate smoothing splines \citep{tait2006thin,tait2012assessment}. For the evaluation, we compared national climatologies of wind speed, temperature, rainfall and irradiance (Supplementary Figure~S2), together with daily comparisons of all four variables at selected wind-farm, high-elevation and urban locations (Supplementary Figures~S1 and~S3--S8; Table~S1). Qualitatively, NZRA and VCSN exhibit similar day-to-day variability at most locations and broadly consistent climatological patterns across much of New Zealand. For wind speed, these findings are consistent with previous evaluations of NZRA against station observations \citep{pirooz2023,safaeipirooz2022reanalysis}. Larger discrepancies between NZRA and VCSN are apparent at higher elevations, particularly for wind speed and rainfall. However, relatively few stations and rain gauges constrain VCSN estimates at high elevations \citep{tait2012assessment}, making it difficult to reliably assess NZRA skill over these regions. For example, over the central Southern Alps, mean NZRA wind speeds were $7$--$8~\mathrm{m\,s^{-1}}$ higher than those in VCSN. We anticipate that this difference partly reflects an underestimation of wind speeds in VCSN, given the stronger winds expected over exposed terrain.

While VCSN is widely used as an observational reference in studies across New Zealand \citep[e.g.,][]{rampal2022high,gibson2024dynamical,stuart2025precipitation,bailie2024quantile,campbell2024comparison,rampal2026downscaling}, NZRA has two important advantages for assessing wind and solar resource availability. First, its finer spatial resolution (1.5~km compared with approximately 5~km) and representation of atmospheric dynamics allow it to better capture the effects of complex terrain on local wind speeds, which are difficult to represent through spatial interpolation alone. Second, the 30-minute output from NZRA allows us to examine sub-daily variability in wind speed and solar irradiance, which is particularly important for characterising the intermittency of wind and solar resources and cannot be assessed using daily VCSN data. All NZRA 30-minute timestamps were converted from UTC to fixed New Zealand Standard Time (NZST, UTC+12) before calculating daily averages.

\subsection{ERA5 atmospheric circulation}

To examine the synoptic circulation associated with widespread droughts, we extracted mean sea-level pressure (MSLP) and 850-hPa zonal and meridional winds over the wider New Zealand region from ERA5 \citep{hersbach2020} on its 0.25$\degree$ grid over 1990--2018. Six-hourly ERA5 fields were integrated to daily means aligned with fixed NZST days, and anomalies were calculated relative to the 1990--2018 calendar-month climatology. Corresponding daily 1.5-m air temperature and rainfall anomalies during widespread droughts were obtained from NZRA, with composite rainfall also expressed as a percentage of the matching 1990--2018 calendar-month mean (ratio of composite mean rainfall to climatological mean). North Island and South Island area averages were calculated using cosine-latitude weighting over each main island.

\subsection{Renewable infrastructure and reporting regions}

We identified operating wind (19 sites), utility-scale solar (22 sites) and hydroelectric (31 schemes) assets from Electricity Authority generation datasets \citep{electricityauthorityfleet}, combined with physical plant locations from Land Information New Zealand (LINZ) mapping and public project records. For solar infrastructure, we focus on utility-scale solar farms rather than regional distributed-solar totals because distributed rooftop installations vary widely in location. To capture this urban spread, we additionally evaluate 32 major New Zealand urban areas. Sites used in this study are mapped in Figure~\ref{fig:resources}a and listed in Supplementary Tables~S2--S4. We sampled wind and solar values from the nearest NZRA land cell. Grid-cell elevation and surface roughness can differ from those at the site, particularly on exposed ridges and near coasts, which can affect estimated site wind speeds. Proposed and pipeline projects were excluded from the analysis. We also did not consider battery storage, including batteries co-located with solar generation, as our analysis focuses on the meteorological resource rather than on how generation is dispatched or stored. To assess regional correlations and renewable-energy droughts, the NZRA land domain was divided into 12 reporting regions: Northland, Auckland, Waikato, Bay of Plenty--Central Plateau, Gisborne--Hawke's Bay, Taranaki--Manawat\={u}--Whanganui, Wellington--Wairarapa, Nelson--Tasman--Marlborough, West-central South Island, Canterbury, Otago, and Southland--Fiordland. The regions were defined by assigning each NZRA land cell to the nearest of 12 prescribed seed locations, chosen to represent broad geographic areas from north to south (Figure~\ref{fig:resources}b). They do not follow administrative boundaries, Electricity Authority regions or data-derived clusters, and are used only to assess inter-regional correlations and the occurrence and spatial extent of renewable-resource droughts. 

\subsection{Wind Speed}

The 10-m wind speed was calculated from the zonal and meridional wind components:

\begin{equation}
U_{10}(t,x)=\sqrt{u_{10}(t,x)^2+v_{10}(t,x)^2}.
\end{equation}

Wind speeds were extrapolated from 10 m to a representative turbine hub height of 100 m using a power law:

\begin{equation}
U_{100}(t,x)=U_{10}(t,x)\left(\frac{100}{10}\right)^\alpha,
\end{equation}
with a wind-shear exponent of \(\alpha=1/7\). The extrapolation was applied to each 30-minute value before calculating daily means. As the fixed shear exponent does not represent local variations in terrain, surface roughness or atmospheric stability, \(U_{100}\) is interpreted as a regional wind-resource estimate rather than a site-specific turbine prediction. Since the extrapolation applies a constant multiplier to all wind speeds, the percentile-based identification of wind-drought days is equivalent to that obtained using 10-m wind speeds and their corresponding percentile threshold. The extrapolation therefore affects the absolute wind speeds and estimated turbine operating conditions, but not the identification or duration of wind-drought events.
Daily-averaged wind speeds are used to describe droughts (Section~\ref{sec:droughts}), while half-hourly \(U_{100}\) fields are used to characterise sub-daily behaviour. From the half-hourly fields, we calculated the percentage of time with wind speeds below \(3~\mathrm{m\,s^{-1}}\), between \(3\) and \(25~\mathrm{m\,s^{-1}}\), between \(12\) and \(25~\mathrm{m\,s^{-1}}\), and above \(25~\mathrm{m\,s^{-1}}\), where \(3\), \(12\) and \(25~\mathrm{m\,s^{-1}}\) are representative turbine cut-in, rated and cut-out speeds, respectively \citep{archer2007supplying,carrillo2013review}. The \(12\)--\(25~\mathrm{m\,s^{-1}}\) band therefore corresponds to rated-power operation. We also defined a low-wind lull as an uninterrupted sequence of half-hourly wind speeds below \(3~\mathrm{m\,s^{-1}}\), which measures short-duration persistence of low wind, in contrast to the daily wind droughts defined below.

\subsection{Shortwave irradiance}

\begin{figure}[pos=htbp]
\centering
\includegraphics[width=0.92\textwidth]{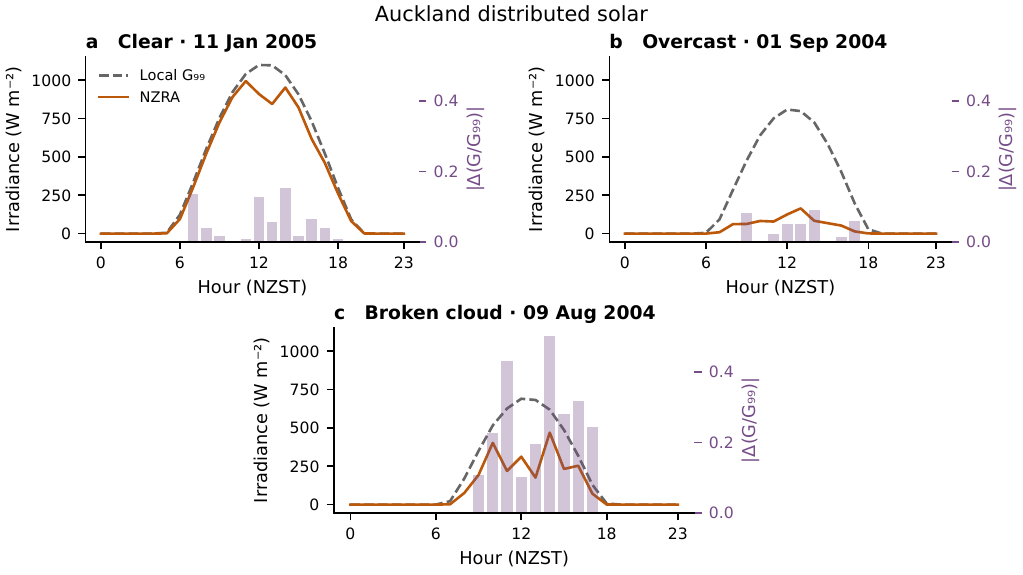}
\caption{Examples illustrating the hourly solar-intermittency index. The panels compare NZRA hourly irradiance with the empirical near-clear-sky envelope, \(G_{99}\), and show the resulting clear-sky index, \(k_c=G_h/G_{99}\). A clear day and a uniformly cloudy day produce relatively small changes between consecutive hours, whereas broken-cloud conditions produce a larger intermittency index because irradiance fluctuates more strongly. Solar intermittency is calculated between consecutive hours for which the near-clear-sky reference reaches \(100~\mathrm{W\,m^{-2}}\).}
\label{fig:solarintermittency}
\end{figure}

We used surface downward shortwave irradiance from NZRA (\(\mathrm{W\,m^{-2}}\)) as a measure of the solar resource available for photovoltaic generation. To identify solar droughts (Section~\ref{sec:droughts}), we calculated 24-hour mean irradiance from all 48 half-hourly values, including zeros at night, following \citet{richardson2023}. To assess daylight solar conditions, we averaged each pair of half-hourly values to obtain hourly irradiance (\(G_h\)), and then calculated the hourly clear-sky index, \(k_c=G_h/G_{99}\), where \(G_{99}\) represents near-clear-sky irradiance at that location and time of day. For each grid cell and hour of the day, we computed the 99th percentile of hourly irradiance in each calendar month over 1990--2018 and interpolated between monthly midpoints. This gives a local estimate of irradiance under near-clear skies that follows the seasonal cycle and the changing elevation of the sun through the day. For the high-resource fractions in Figures~\ref{fig:resources}j and~\ref{fig:operating}a, and for hourly solar lulls and variability, we used hours with a near-clear-sky reference of at least \(100~\mathrm{W\,m^{-2}}\). This cutoff excludes hours near dawn and dusk when dividing by a small reference makes the index sensitive to small irradiance differences. The reference is derived from hourly mean irradiance. Among the valid daylight hours, we calculated the fractions with low (\(k_c<0.20\)), intermediate (\(0.20\leq k_c<0.80\)) and high (\(k_c\geq0.80\)) irradiance relative to near-clear skies. The regional high-resource comparison uses \(k_c>0.80\). A solar lull is a run of consecutive low-resource hours within the same day. Figure~\ref{fig:solarintermittency} illustrates the index on clear, uniformly cloudy and broken-cloud days. Figure~\ref{fig:resources}c--e shows the mean wind speed, shortwave irradiance and rainfall alongside existing renewable infrastructure.

\subsection{Wind and Solar Drought Definitions}\label{sec:droughts}

Similar to \citet{richardson2023}, we defined renewable-resource droughts using 24-hour means of 100-m wind speed and surface downward shortwave irradiance. We use daily means to focus on multi-day droughts rather than shorter lulls, as these may have greater impacts on electricity supply.

A drought occurs when the daily mean falls below a single national threshold for that resource. To calculate each threshold, we first averaged valid NZRA land cells within each of the 12 reporting regions, weighted by the cosine of latitude. We then pooled the daily regional means over 1990--2018 and took the 25th percentile separately for wind and solar. The resulting thresholds were \(T_W=3.81~\mathrm{m\,s^{-1}}\) for wind speed and \(T_S=89.0~\mathrm{W\,m^{-2}}\) for irradiance. We use fixed thresholds rather than seasonally varying or local percentiles, as drought severity is intended to reflect the absolute amount of resource available. The thresholds describe resource scarcity, not limits on electricity generation. Because these fixed thresholds are computed from year-round data, solar droughts occur predominantly during winter, when short days and low sun angles regularly bring daily irradiance below \(T_S\). Compound droughts therefore largely reflect wind droughts occurring during the winter solar minimum.

\begin{figure}[pos=htbp]
\centering
\includegraphics[width=0.95\textwidth]{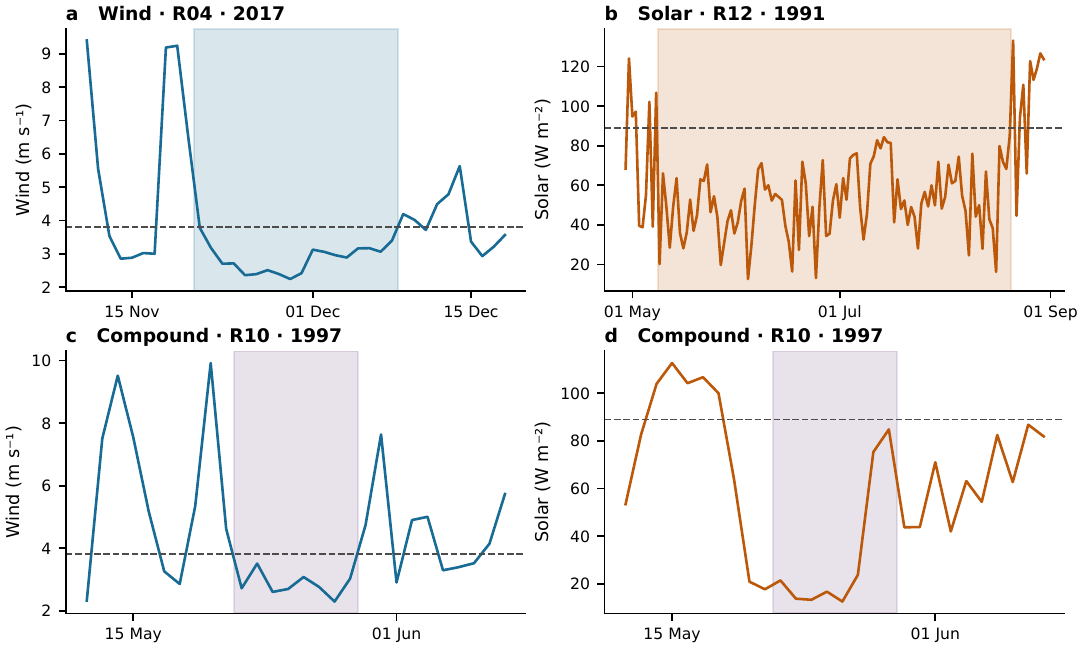}
\caption{Examples of regional droughts: (a) wind in Bay of Plenty--Central Plateau (R04), (b) solar in Southland--Fiordland (R12), and (c,d) wind and solar during the same compound drought in Canterbury (R10). Dashed lines mark the national thresholds; shading marks the event duration. Among events lasting at least three days, the wind and solar examples had the largest cumulative deficits for their respective resources. The compound example had the largest sum of wind and solar deficits after each was divided by its threshold.}
\label{fig:hotspots}
\end{figure}

We applied the thresholds at two scales: to the daily mean at each 1.5-km land grid cell, which captures local differences in drought frequency and duration, and to the daily mean of each regional average, which identifies widespread droughts at regional to national scales. At either scale, a wind-drought day occurred when \(U_{100}<T_W\), a solar-drought day when \(G<T_S\), and a compound-drought day when both conditions held at the same location on the same day. Regional droughts therefore describe low regional-mean resource, not the fraction of cells in drought.
Drought frequency is defined as the percentage of days on which the daily mean falls below the threshold. A drought event is a run of consecutive drought days. At the national scale, we define a widespread drought episode as an uninterrupted run of complete days on which at least five of the 12 reporting regions are simultaneously in drought, and define its peak day as the first day on which the maximum number of regions is affected. For each event, we calculated the cumulative deficit as the sum of the daily shortfalls below the threshold, retaining separate wind and solar deficits for compound events. Figure~\ref{fig:hotspots} illustrates how the thresholds identify regional events.

\subsection{Geographic Diversification: Inter-regional Correlations and Drought Co-occurrence}

Geographic diversification can reduce the impact of resource shortages if regions experience low wind or solar resource at different times. We assess this using correlations between regional daily anomalies and the co-occurrence of regional droughts \citep{richardson2026wind}.

We first examine inter-regional correlations in wind and solar variability. Weak or negative correlations are of particular interest, as low resource availability in one region may coincide with more favourable conditions elsewhere. For each variable, we removed the mean seasonal cycle by subtracting the 1990--2018 climatological mean for the corresponding calendar month from each daily value. We then removed a linear trend from each weighted regional average series. The resulting daily anomalies indicate whether resource availability was higher or lower than usual for that time of year. We used the Pearson correlation to quantify co-variability between regions. Correlations close to one indicate that anomalies tend to occur in the same direction, values close to zero indicate relatively independent variability, and negative values indicate that resources tend to vary in opposite directions and therefore offer the greatest potential for diversification.

We then measured how often pairs of regions experienced drought on the same days. Droughts were identified as described in Section~\ref{sec:droughts}, and their co-occurrence was quantified using the Jaccard index. For each pair of regions \(r\) and \(s\), we retained only days with valid data in both regions. If \(A_r\) and \(A_s\) are their respective sets of drought days, then
\begin{equation}
J_{rs}=\frac{|A_r\cap A_s|}{|A_r\cup A_s|}.
\end{equation}
The index is the fraction of days with drought in either region on which both were in drought. It ranges from zero (no shared drought days) to one (identical drought days) and was calculated separately for wind, solar and compound droughts.

\section{Results}

\begin{figure}[pos=htbp]
\centering
\includegraphics[width=\textwidth,height=0.80\textheight,keepaspectratio]{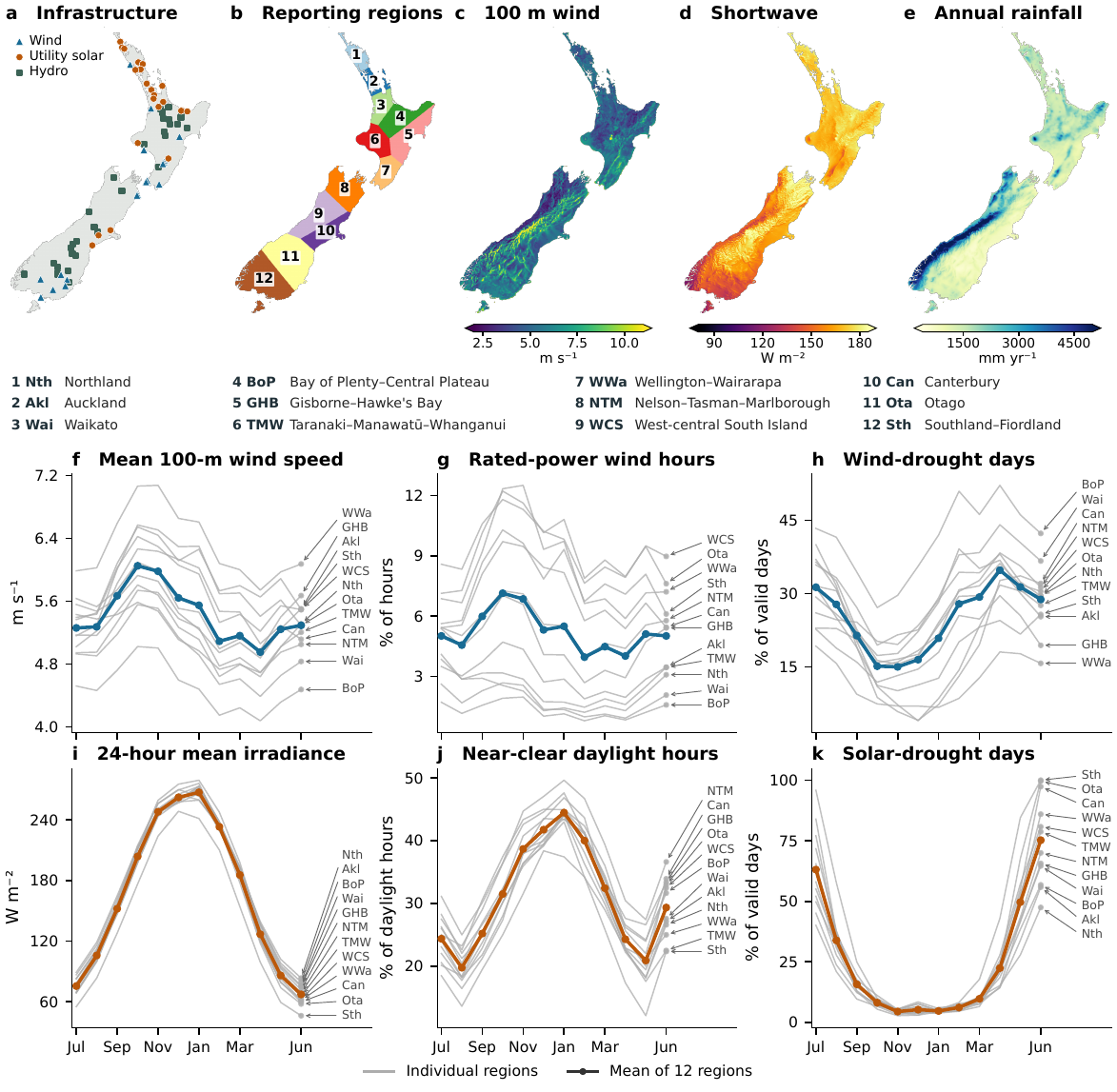}
\caption{Renewable infrastructure, reporting regions and mean resource climatology over 1990--2018. (a) Operating wind (triangles), utility-scale solar (circles) and hydroelectric (squares) assets. (b) The 12 reporting regions, numbered from north to south, and the abbreviations used in later figures: 1~Nth, Northland; 2~Akl, Auckland; 3~Wai, Waikato; 4~BoP, Bay of Plenty--Central Plateau; 5~GHB, Gisborne--Hawke's Bay; 6~TMW, Taranaki--Manawat\={u}--Whanganui; 7~WWa, Wellington--Wairarapa; 8~NTM, Nelson--Tasman--Marlborough; 9~WCS, West-central South Island; 10~Can, Canterbury; 11~Ota, Otago; 12~Sth, Southland--Fiordland. (c) Mean 100-m wind speed, (d) 24-hour mean downward shortwave radiation and (e) mean annual rainfall from NZRA. Panels (f--k) show monthly regional climatologies of (f) mean 100-m wind speed, (g) rated-power wind hours (\(12\)--\(25~\mathrm{m\,s^{-1}}\)), (h) wind-drought days, (i) 24-hour mean irradiance, (j) near-clear daylight hours (daylight hours with \(G/G_{99}>0.80\), i.e. above 80\% of the local near-clear-sky reference) and (k) solar-drought days. Arrows on the right of (f--k) point to each region's June value. Bold curves with markers give the equally weighted monthly means of the 12 regions from July to June.}
\label{fig:resources}
\end{figure}

We first examine how the wind and solar resources available for electricity generation vary across New Zealand's 12 reporting regions (Figure~\ref{fig:resources}), and how often each region experiences drought. We then examine the spatial extent of wind, solar and compound droughts. To assess the potential benefits of geographic diversification, we compare wind and solar variability between regions and identify which regions tend to experience drought at the same time. %Finally, we examine how drought frequency varies with the El Ni\~no--Southern Oscillation (ENSO).

\begin{figure}[pos=htbp]
    \centering
    \includegraphics[width=0.88\textwidth,height=0.82\textheight,keepaspectratio]{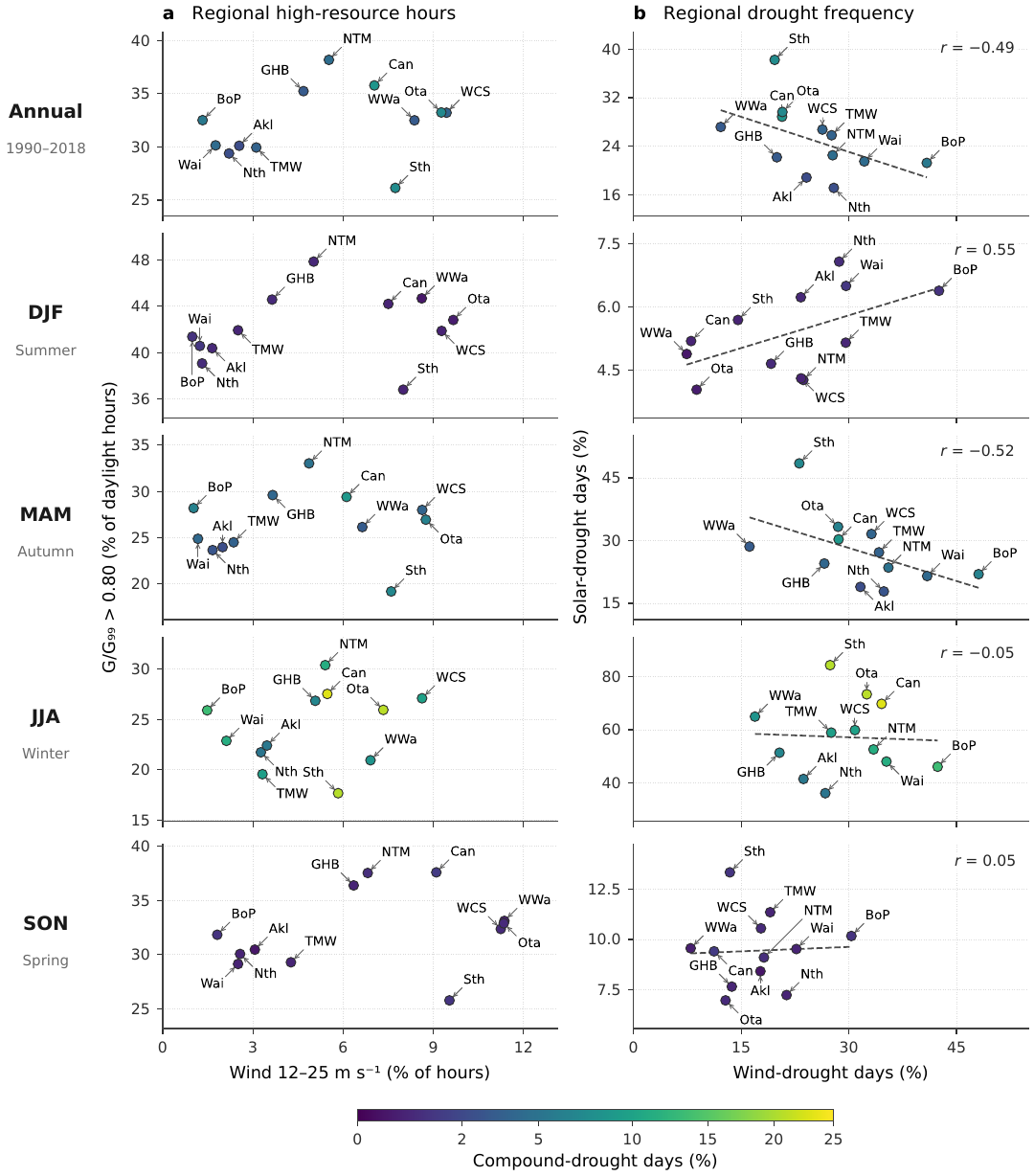}
    \caption{Regional high-resource conditions and renewable-resource drought frequency over 1990--2018. (a) Percentage of hours with rated-power wind (\(12\)--\(25~\mathrm{m\,s^{-1}}\) at 100~m) against the percentage of daylight hours with \(G/G_{99}>0.80\) for each reporting region. (b) Percentage of days in wind drought against the percentage of days in solar drought for each reporting region, calculated from the regional mean series and defined using the fixed thresholds \(T_W=3.811~\mathrm{m\,s^{-1}}\) and \(T_S=89.04~\mathrm{W\,m^{-2}}\). In both panels, colour shows the percentage of days in compound drought. Region abbreviations follow Figure~\ref{fig:resources}.}
    \label{fig:operating}
\end{figure}

\subsection{Climatological Mean Resources and High-Potential Conditions}

Mean 100-m wind speeds are highest over the Southern Alps and the mountain ranges of the lower North Island, and lowest in sheltered valleys and inland basins (Figure~\ref{fig:resources}c). Daily mean shortwave irradiance generally decreases towards the south. It is highest in Northland and Nelson--Tasman--Marlborough (about \(175~\mathrm{W\,m^{-2}}\)) and lowest in Southland--Fiordland (about \(143~\mathrm{W\,m^{-2}}\)) (Figure~\ref{fig:resources}d). Rainfall is not a focus of this study, but is shown as context for hydroelectric generation. It is highest along the Southern Alps and in Fiordland, where runoff feeds the major South Island hydro lakes and rivers (Figure~\ref{fig:resources}e). Hydroelectric infrastructure is concentrated in the southern South Island, mainly east of the Southern Alps, and along the Waikato River in the North Island, whereas utility-scale solar farms are concentrated mainly in the upper North Island and Canterbury (Figure~\ref{fig:resources}a). Operating wind farms are concentrated primarily in the lower North Island and the far south of the South Island, with smaller numbers in Northland, Waikato, Hawke's Bay, Taranaki and Marlborough (Figure~\ref{fig:resources}a).

Across the year, all 12 regions follow similar seasonal cycles, differing mainly in their overall magnitude (Figure~\ref{fig:resources}f--k). Mean wind speeds and rated-power wind hours (hours with 100-m winds of \(12\)--\(25~\mathrm{m\,s^{-1}}\), when turbines operate near full output) peak in spring and are lowest in late-summer and autumn, although the strength of this seasonal cycle varies between regions. By contrast, solar irradiance and near-clear daylight hours (daylight hours with irradiance exceeding 80\% of the local near-clear-sky envelope, \(G/G_{99}>0.80\)) vary much more sharply, peaking in summer and falling to a winter minimum across every region. We further show how resource availability varies among individual infrastructure sites in Supplementary Figure~S9. Supplementary Figure~S10 shows the seasonal cycles of wind, solar radiation and rainfall across New Zealand and at infrastructure and urban locations. Supplementary Figures~S11 and~S12 compare operating conditions across New Zealand and at infrastructure sites. Overall, our results for wind agree with \citet{poletti2021understanding}, who found that simulated New Zealand wind generation peaks in spring and is lowest in autumn.

To compare how often each region experiences strong winds and sunny skies, we plot rated-power wind hours (\(12\)--\(25~\mathrm{m\,s^{-1}}\)) against near-clear daylight hours (\(G/G_{99}>0.80\); Figure~\ref{fig:operating}a). On an annual average, Canterbury, Otago, Wellington--Wairarapa and West-central South Island are favourable for both resources, with rated-power winds in 7--9\% of hours and near-clear skies in 33--36\% of daylight hours. By contrast, Northland, Auckland and Waikato sit at the lower end for both (about 2--3\% and 29--30\%). Other regions favour one resource over the other: Southland--Fiordland has frequent rated-power winds (7.7\%) but the fewest near-clear daylight hours (26\%), whereas Nelson--Tasman--Marlborough is the sunniest region (38\%) with moderate wind (5.5\%). Across the four seasons, this regional ranking changes little, with mainly the overall values shifting through the year (Figures~\ref{fig:resources}g,j and~\ref{fig:operating}a). Regions with strong average resources can also be highly variable from hour to hour: mean hourly wind-speed changes are largest in Canterbury and Otago (about \(1.2~\mathrm{m\,s^{-1}}\)) and smallest in Northland and Auckland (\(0.75~\mathrm{m\,s^{-1}}\)), whereas hourly solar variability is more uniform nationwide (Supplementary Figure~S13).

\subsection{Renewable Resource Drought Duration and Frequency}

Rated-power wind and near-clear daylight hours show how often resources are favourable. We now turn to their absence, focusing on prolonged periods when wind or solar resources are low. Because renewable resource droughts can persist for several days, we use daily mean fields and count the days on which the regional daily mean wind speed or irradiance falls below its national threshold (Figure~\ref{fig:operating}b). Across the 12 reporting regions, annual wind- and solar-drought frequencies are negatively correlated (\(r=-0.49\)), with regions experiencing more wind droughts generally experiencing fewer solar droughts. This spatial relationship may reflect regional differences in terrain, wind exposure and latitude, as well as the contrasting weather conditions associated with wind and solar droughts. For example, Bay of Plenty--Central Plateau has the most wind droughts (41\% of days) but relatively few solar droughts (21\%), whereas Wellington--Wairarapa and Southland--Fiordland have fewer wind droughts (12\% and 20\%) and more solar droughts (27\% and 38\%). 

Drought frequency varies strongly through the year (Figures~\ref{fig:resources}h,k and~\ref{fig:operating}b). Across most regions, wind droughts are least common in spring (averaging 17\% of days) and peak between March and July, with the highest regional rates in autumn (averaging 32\%). Solar droughts follow the seasonal cycle of solar insolation, peaking strongly from May to August. They affect more than half of winter days on average (57\%, and up to 84\% in Southland--Fiordland), while remaining rare in summer and spring (5--9\%). Compound droughts follow a similar pattern, remaining rare in summer and spring (below 1.4\% of days in every region), moderate in autumn, and most frequent in winter, when they exceed 20\% of days in Canterbury, Otago and Southland--Fiordland (Figure~\ref{fig:operating}b). The inverse relationship between regional wind and solar droughts seen annually holds in autumn, but weakens in winter and spring and reverses in summer when solar droughts are rare everywhere. 

\begin{figure}[pos=htbp]
    \centering
    \includegraphics[width=0.92\textwidth,height=0.78\textheight,keepaspectratio]{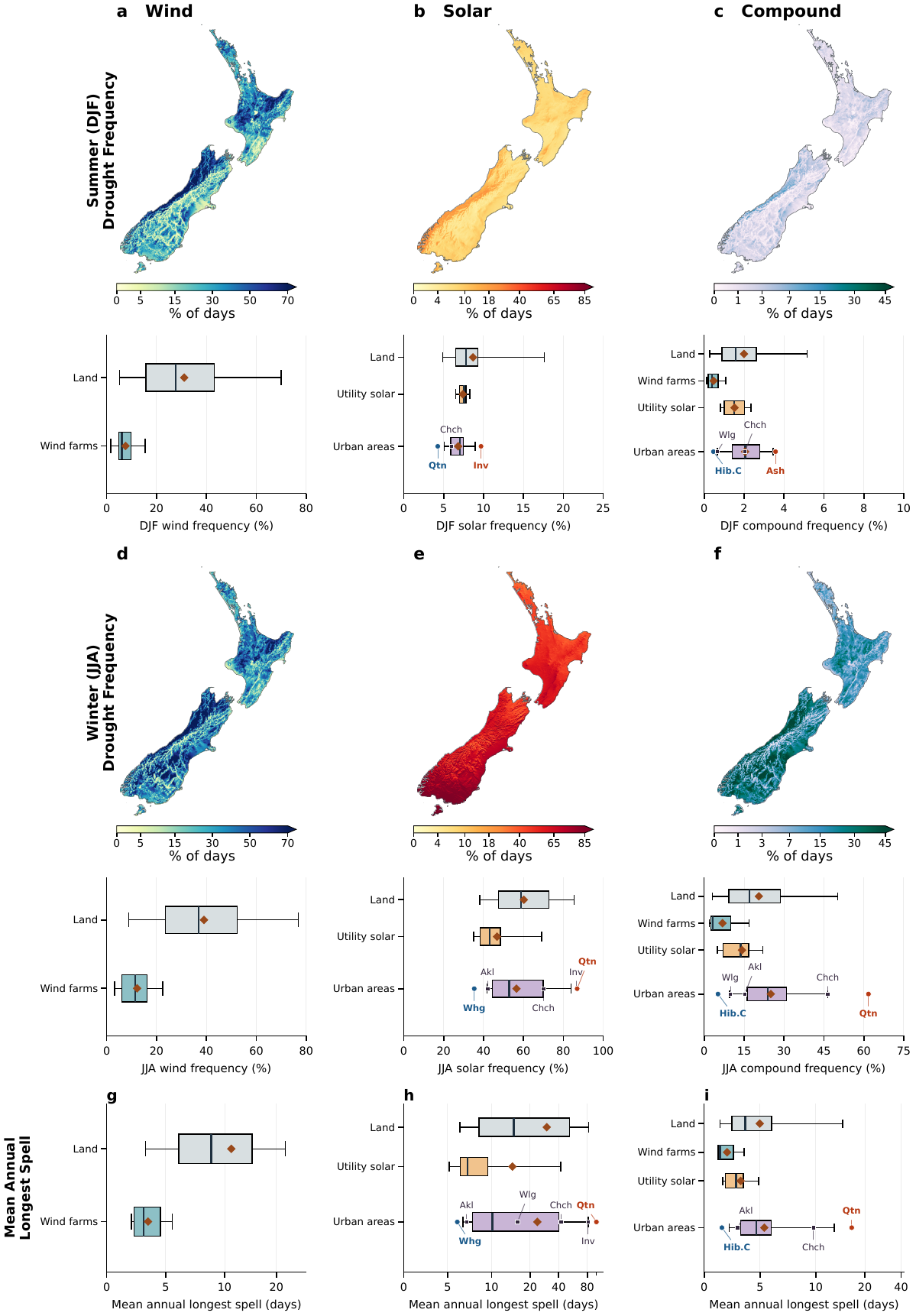}
    \caption{Seasonal frequency of wind, solar and compound droughts. Maps show the percentage of seasonal days in drought at each 1.5-km land cell in (a--c) summer (DJF) and (d--f) winter (JJA) using the fixed annual thresholds (\(T_W=3.81~\mathrm{m\,s^{-1}}\), \(T_S=89.0~\mathrm{W\,m^{-2}}\)). Box plots beneath each map compare seasonal drought frequency over all land pixels (Land) with operating wind farms (19 sites), utility-scale solar farms (22 sites) and 32 major New Zealand urban areas (Urban areas, shown for solar and compound drought), with vertical lines marking the median and diamonds marking the mean. Coloured circles on the Urban areas distributions mark the lowest (blue) and highest (red) urban centres alongside selected major cities (Akl, Auckland; Wlg, Wellington; Chch, Christchurch; Inv, Invercargill; Whg, Whang\={a}rei; Hib.C, Hibiscus Coast; Ash, Ashburton; Qtn, Queenstown). Bottom panels (g--i) show the corresponding distributions of the mean annual longest drought spell (linear axis to 12 days and logarithmic above).}
    \label{fig:drought-geography}
\end{figure}

Local terrain and latitude strongly shape the spatial pattern of drought frequency and duration (Figure~\ref{fig:drought-geography}). Wind droughts occur most often in sheltered inland valleys and basins in both summer and winter (Figure~\ref{fig:drought-geography}a,d). Across all land pixels, the typical (mean annual) longest wind drought has a spatial median of 9 days (Figure~\ref{fig:drought-geography}g). Solar droughts are generally rare in summer (Figure~\ref{fig:drought-geography}b), but become markedly more frequent towards the south in winter (Figure~\ref{fig:drought-geography}e). This north--south gradient in winter solar droughts is largely a result of the decrease in solar insolation with latitude, but may also reflect regional differences in cloud cover. In summer, latitudinal differences are much smaller, yet solar droughts remain slightly more frequent in the far south and along the western ranges, also suggesting that cloud cover plays a role. Across all land pixels, the typical longest solar drought has a spatial median of 13 days nationwide (Figure~\ref{fig:drought-geography}h) and 74 days in Southland--Fiordland. As for compound droughts, they occur rarely during summer but are more frequent during winter (Figure~\ref{fig:drought-geography}c,f), with a typical longest spell of 4 days (spatial median over all land pixels; Figure~\ref{fig:drought-geography}i). Supplementary Figure~S14 shows the spatial patterns of the mean annual longest spells and the record longest spells.

At operating wind farms, drought frequency is substantially lower than over all land pixels in both summer and winter (Figure~\ref{fig:drought-geography}a,d), with annual rates ranging from 2\% to 26\% of days across all 19 sites (3--18\% across major grid-connected wind farms; Supplementary Figure~S15) and 18 of 19 sites falling within the lowest quarter of all land pixels. Utility-scale solar farms also sit in lower-drought locations than land overall, with annual solar-drought frequencies ranging from 16\% in Northland to 31\% in South Canterbury (Supplementary Figure~S15) and more than three-quarters (17 of 22) falling within the lowest quarter of all land pixels. Across New Zealand's 32 major urban areas, which illustrate the wider geographic spread of rooftop solar, annual solar-drought frequency ranges from 17\% in Whang\={a}rei to 42\% in Invercargill (Supplementary Figure~S15). Seasonally, urban solar droughts are infrequent in summer (4--10\% of days) but rise sharply in winter from 35\% in Whang\={a}rei to 87\% in Queenstown (Figure~\ref{fig:drought-geography}b,e). Compound droughts are rare in summer across both infrastructure and urban locations (below 4\% of days everywhere), and in winter remain much less frequent at wind farms (median 3\%) than across urban areas (5--62\%, highest in sheltered Queenstown and lowest in coastal Hibiscus Coast; Figure~\ref{fig:drought-geography}c,f).

\subsection{Spatial extent of droughts}

For grid resilience, it is important to understand not only how often
individual regions experience drought, but also whether many regions
experience scarcity at the same time. We begin with three historical
case studies illustrating widespread droughts that reached all 12
reporting regions, before quantifying how frequently and how persistently
multi-region scarcity occurs across 1990--2018. 

\begin{figure}[pos=htbp]
\centering
\includegraphics[width=0.96\textwidth,height=0.78\textheight,keepaspectratio]{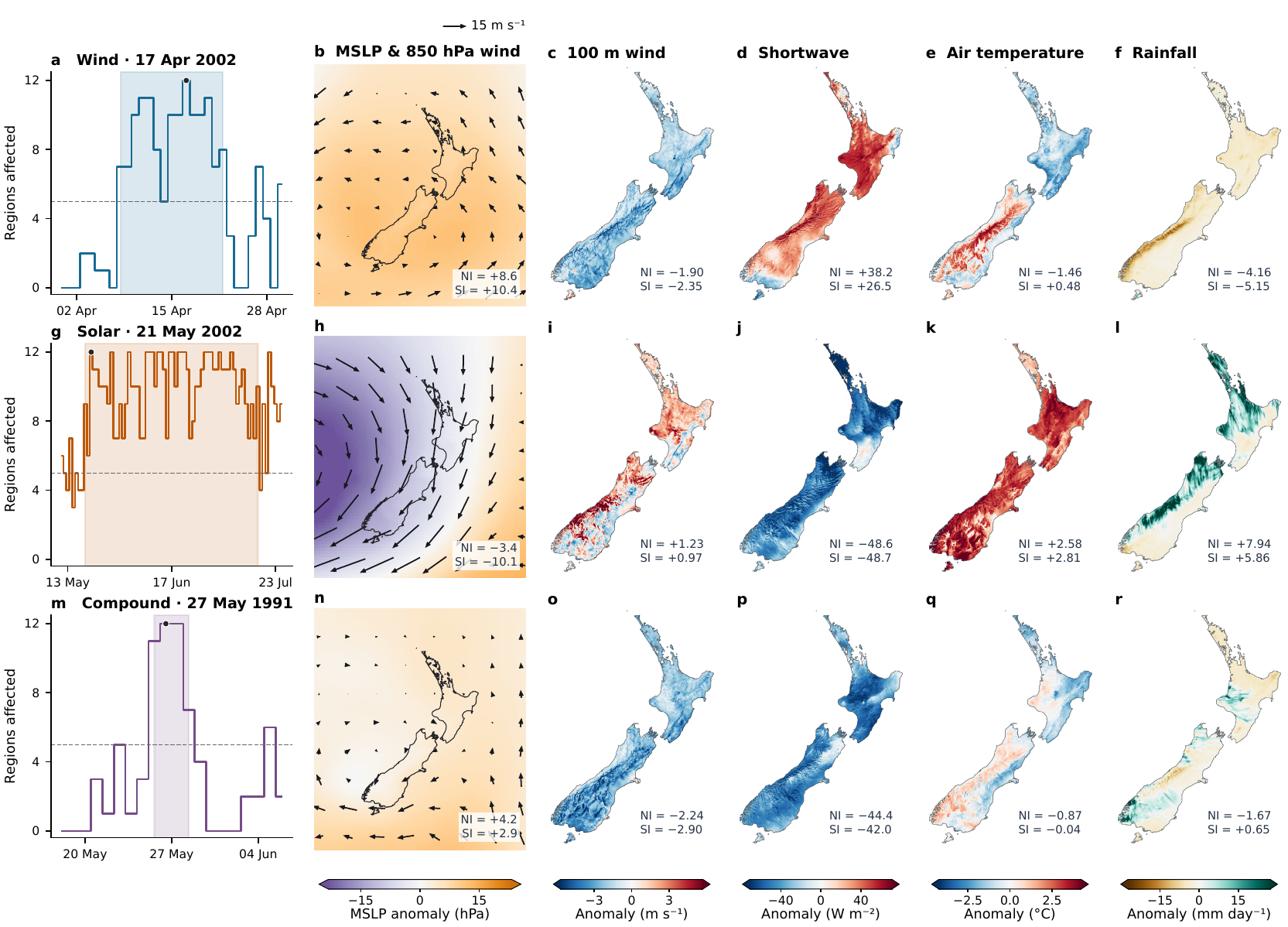}
\caption{Three example case studies of widespread renewable-resource droughts that affected all 12 reporting regions: wind (top row, 8--22 April 2002), solar (middle row, 19 May--17 July 2002) and compound drought (bottom row, 26--29 May 1991). The first column (a, g, m) shows the number of regions in drought over time, with shading marking the widespread episode (\(\ge 5\) regions affected, dashed line) and the dot marking the peak day. The remaining columns show peak-day anomalies relative to the 1990--2018 calendar-month climatology: ERA5 mean sea-level pressure (MSLP) and 850-hPa winds (b, h, n), and NZRA 100-m wind speed (c, i, o), shortwave radiation (d, j, p), air temperature (e, k, q) and daily rainfall (f, l, r). Inset values show North Island (NI) and South Island (SI) averages.}
\label{fig:widespread-cases}
\end{figure}

Figure~\ref{fig:widespread-cases} shows three historical widespread episodes,
defined as consecutive days on which at least five regions are in
drought, that each reached all 12 reporting regions. The first example
shows a 15-day wind drought from 8--22 April 2002, driven by a high-pressure anomaly over the country that produced weaker-than-normal winds across all 12 regions, accompanied by higher shortwave radiation, cooler surface temperatures over much of the North Island and less rainfall than normal (Figure~\ref{fig:widespread-cases}a--f).
The second example shows a 60-day winter solar drought from
19 May--17 July 2002, associated with a low-pressure anomaly to the west of New Zealand producing northerly flow, slightly stronger winds in parts of the country, warmer temperatures and wetter-than-normal conditions (Figure~\ref{fig:widespread-cases}g--l). The third example shows a
compound drought from 26--29 May 1991, which was much shorter (4 days)
and consisted of a weak high-pressure anomaly with concurrent wind and radiation deficits across nearly the
entire country (Figure~\ref{fig:widespread-cases}m--r).

\begin{figure}[pos=htbp]
    \centering
    \includegraphics[width=0.94\textwidth,height=0.78\textheight,keepaspectratio]{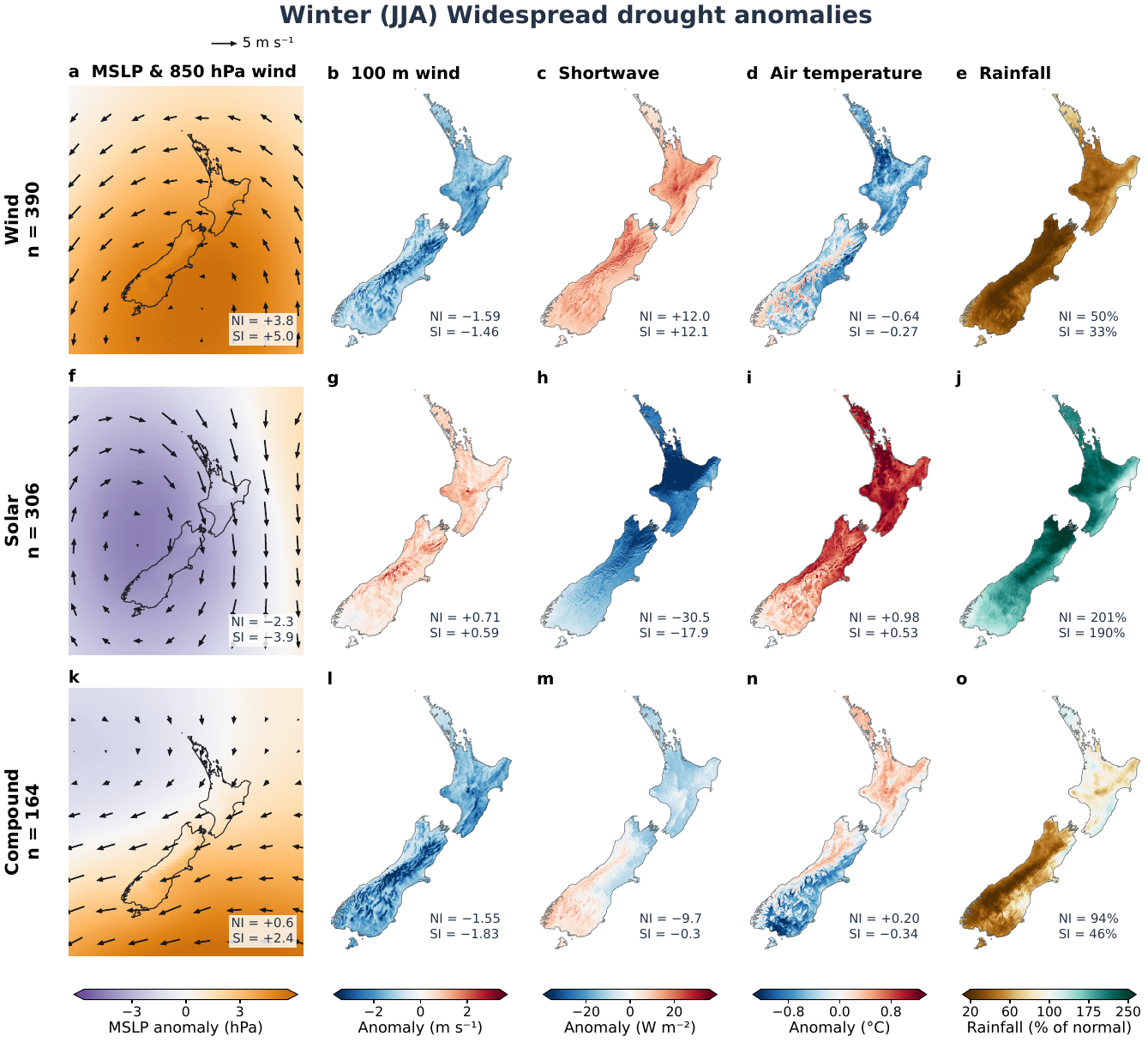}
    \caption{As Figure~\ref{fig:widespread-cases}, but averaged across all widespread winter (JJA) drought episodes for wind (\(n=390\)), solar (\(n=306\)) and compound (\(n=164\)) droughts. The final column (e, j, o) shows rainfall as a percentage relative to the winter (JJA) climatological mean. Inset values show North Island (NI) and South Island (SI) averages.}
    \label{fig:widespread-winter}
\end{figure}

To examine the weather patterns associated with widespread droughts, Figure~\ref{fig:widespread-winter} shows composite anomalies across all widespread winter (JJA) episodes (at least five regions affected), when electricity demand in New Zealand typically peaks \citep{suomalainen2015correlation,mbie2026energy}. Annual and other seasonal composites are shown in Supplementary Figures~S16--S19. Winter wind droughts occur under higher-than-normal mean sea-level pressure (MSLP) over New Zealand, bringing higher shortwave radiation, cooler temperatures and drier-than-normal conditions (Figure~\ref{fig:widespread-winter}a--e). During solar droughts, MSLP is lower than normal with increased northerly flow across the country. Wind speeds are near or slightly above normal, while temperatures are warmer and conditions are wetter than normal (Figure~\ref{fig:widespread-winter}f--j). Winter compound droughts are associated with higher pressure centred south of New Zealand and anomalous easterly flow across the country, bringing weak winds alongside cooler, drier conditions over the South Island (Figure~\ref{fig:widespread-winter}k--o). Shortwave anomalies are small, as these events largely reflect wind droughts occurring while winter irradiance is already low. Overall, wind and solar droughts occur under different weather regimes with generally opposing anomalies. This helps explain why widespread compound droughts are rare and largely confined to autumn and winter, with only one episode each in summer and spring (Supplementary Figures~S17 and~S19).

\begin{figure}[pos=htbp]
\centering
\includegraphics[width=0.95\textwidth,height=0.76\textheight,keepaspectratio]{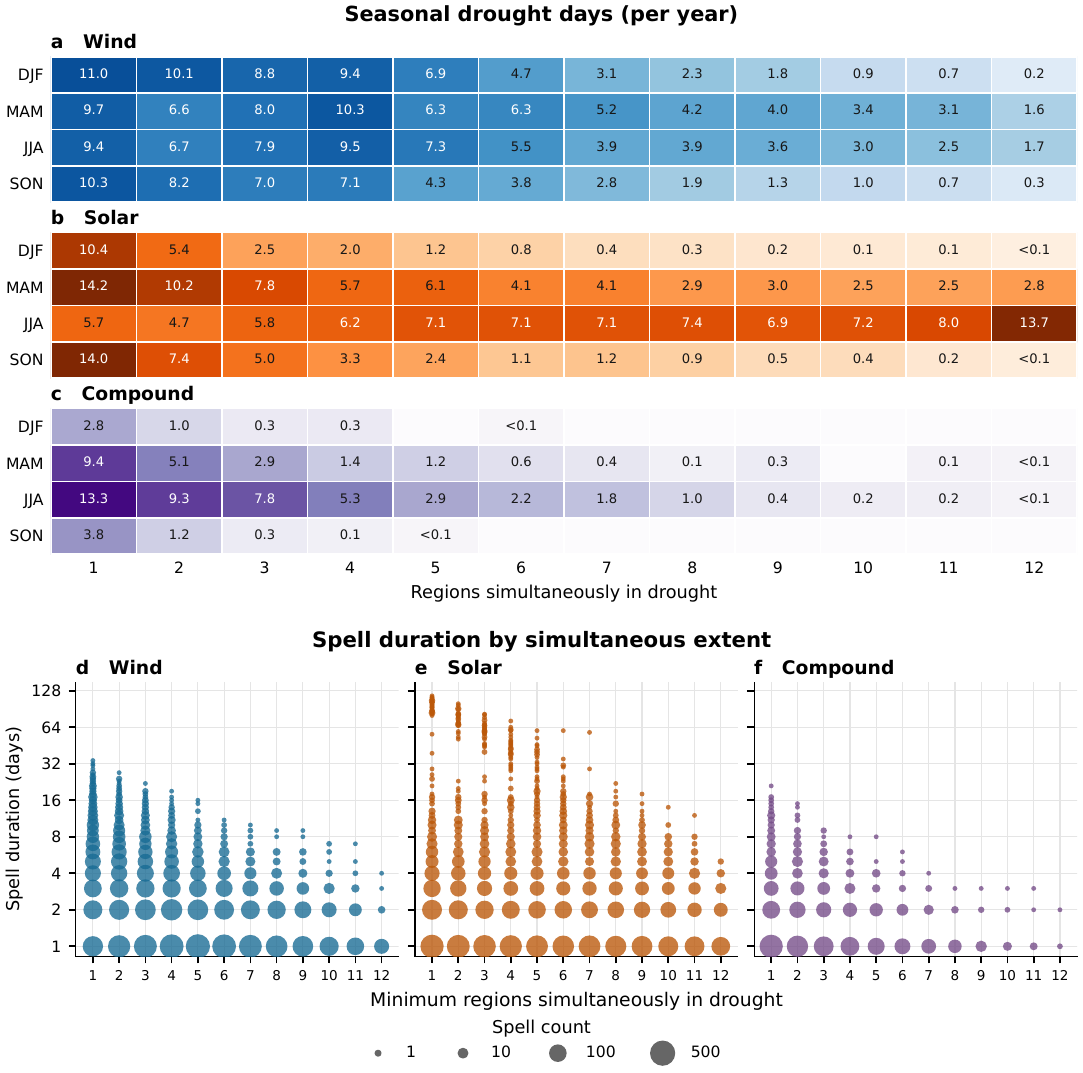}
\caption{Frequency, spatial extent and duration of regional droughts
over 1990--2018.
(a--c) Mean number of drought days per year in each season (DJF, MAM,
JJA, SON) with exactly \(k = 1, \dots, 12\) regions simultaneously in
drought for wind, solar and compound drought (divided by 29 years).
Because the extent classes are mutually exclusive, summing across
columns gives the mean total number of drought days per year in that
season.
Values are rounded to one decimal place (`\(<0.1\)' indicates non-zero
rates below 0.1 days per year; blank cells indicate zero).
(d--f) Distribution of consecutive-day spell durations over the full
29-year record for uninterrupted runs on which at least
\(k = 1, \dots, 12\) regions are simultaneously in drought.
Each extent threshold \(k\) is evaluated independently, so a single
multi-region episode is counted at every threshold it reaches and may
split into multiple shorter spells at higher thresholds; counts
therefore should not be summed across columns.}
\label{fig:affected-region-probabilities}
\end{figure}

Figure~\ref{fig:affected-region-probabilities}a--c shows the mean number
of days per season on which 1 to 12 regions are simultaneously in
drought, following \citet{richardson2023}. Widespread wind droughts
(\(\ge 5\) regions) occur regularly throughout the year, averaging 102
days per year overall and peaking in autumn and winter (34 and 31 days
per season, versus 20 in summer and 16 in spring). By contrast,
nationwide wind droughts affecting all 12 regions are rare, averaging
fewer than 4 days per year (3.8 days), most of which occur between March
and August. Widespread solar droughts are heavily concentrated in
winter, averaging 65 days per winter with \(\ge 5\) regions and 13.7
days with all 12 regions, compared with only 3--7 widespread days (\(\ge 5\) regions) in
summer and spring. Compound droughts are notably rare compared with wind and solar droughts, are much less widespread, and occur almost exclusively in winter. Widespread compound droughts (\(\ge 5\) regions) average 8.8 days per winter and events affecting more than 9 regions are very rare (fewer than 1 day per year on average), while nationwide 12-region compound droughts occurred on only 4 days in 29 years (illustrative site-level weather and estimated capacity factors for extreme Southland spells are shown in Supplementary Figure~S20).

While Figure~\ref{fig:affected-region-probabilities}a--c shows how often
multi-region droughts occur, panels d--f show how long drought spells
last for different numbers of affected regions over the 29-year dataset.
For each threshold of \(k\) regions, a drought spell is defined
independently as consecutive days on which at least \(k\) regions are in
drought at the same time. It is important to note
that because each threshold is counted separately, individual spells
overlap across columns and counts should not be summed across thresholds
(e.g., a \(k = 5\) spell is also counted for \(k < 5\)). The duration of
drought spells decreases substantially as their spatial extent increases. For
example, when at least one region is affected (\(\ge 1\) region), spells
can reach 34 days for wind, 116 days for solar and 21 days for compound
drought, with winter solar droughts frequently merging into multi-month
spells. Supplementary Figure~S21 shows the winter extent of droughts and the relationship between duration and resource deficit for individual regions. For widespread droughts affecting at
least five regions (\(\ge 5\) regions), maximum spell durations drop to
16 days for wind, 60 days for solar and 8 days for compound drought.
Nationwide spells affecting all 12 regions simultaneously are consistently
brief, lasting at most 4 days for wind and 5 days for solar, while
nationwide compound spells are particularly rare and last no longer than
2 days.

\subsection{Regional correlations and drought overlap}

\begin{figure}[pos=htbp]
\centering
\includegraphics[width=0.96\textwidth,height=0.76\textheight,keepaspectratio]{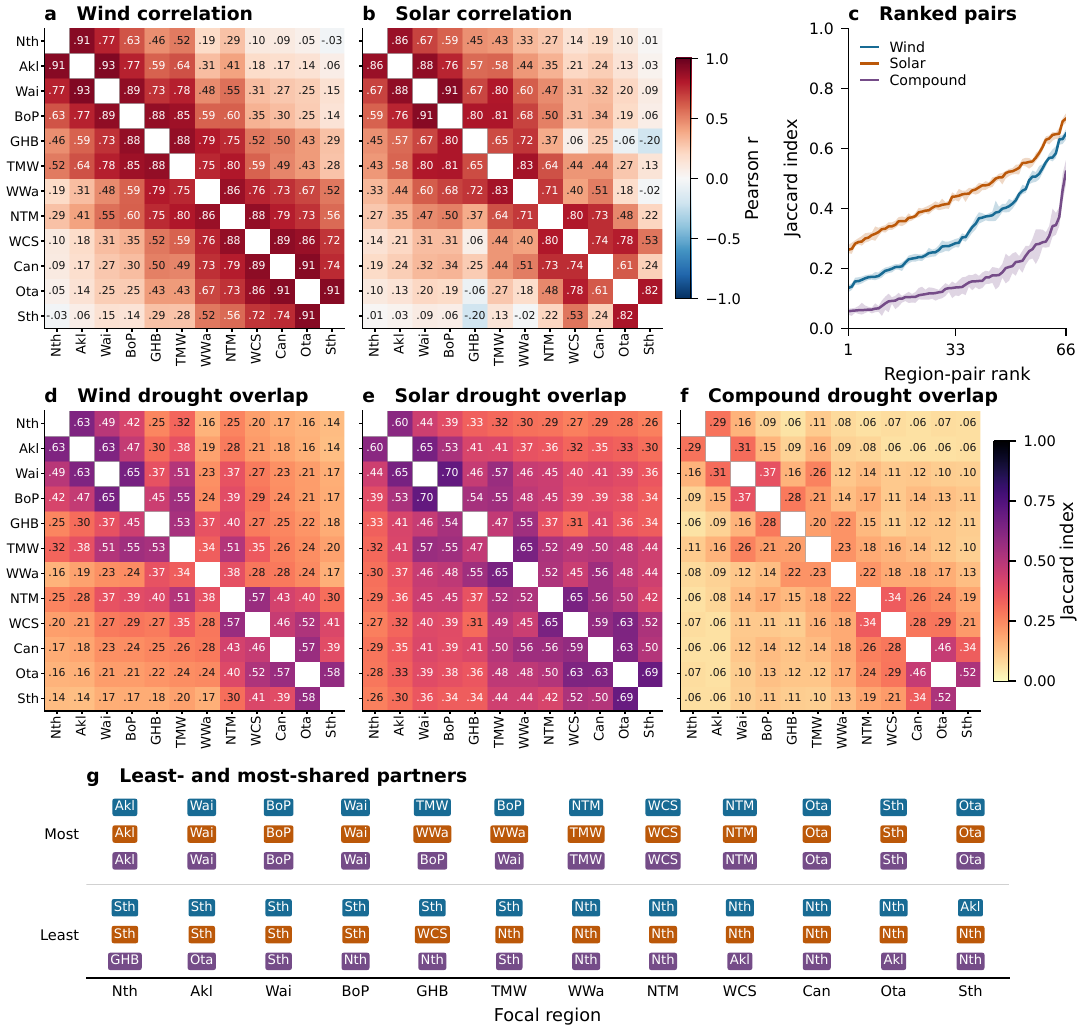}
\caption{Regional correlations and drought overlap across New Zealand's
12 reporting regions, 1990--2018. (a,b) Pearson correlations of daily
regional anomalies in (a) 100-m wind speed and (b) 24-hour mean shortwave
irradiance, after removal of the calendar-month mean and a linear trend.
(c) Drought overlap for all 66 region pairs, ranked separately for each
drought type. Shading shows 95\% intervals estimated by resampling
five-year blocks. (d--f) Fraction of days with drought in either region
on which both experience (d) wind, (e) solar or (f) compound drought.
(g) For each region, the partners with the highest and lowest overlap
for wind (blue), solar (orange) and compound droughts (purple).
Region abbreviations follow Figure~\ref{fig:resources}.}
\label{fig:regional-dependence}
\end{figure}

We next examine how closely daily wind speed and shortwave irradiance vary
between regions and how often regions experience drought on the same days.
Wind correlations are strongest between neighbouring regions, particularly
Auckland and Waikato (\(r=0.93\)), and generally weaken with distance
(Figure~\ref{fig:regional-dependence}a). For example, Northland and
Southland--Fiordland are separated by about \(10^\circ\) of latitude and
have virtually uncorrelated wind anomalies (\(r=-0.03\)). Correlations in
shortwave irradiance are generally weaker than those for wind, although
they can still be strong between neighbouring regions such as Waikato and
Bay of Plenty--Central Plateau (\(r=0.91\),
Figure~\ref{fig:regional-dependence}b). Some region pairs have weak
negative correlations. The clearest example is Gisborne--Hawke's Bay and
Southland--Fiordland (\(r=-0.20\)), for which the correlation is negative
in all four seasons (Supplementary Figure~S22).

We then examine how often drought days coincide between regions using the
Jaccard index, the fraction of days with drought in either region on which
both are in drought (Figure~\ref{fig:regional-dependence}c--f). As with
wind correlations, wind drought overlap is generally greatest between
neighbouring regions and decreases with distance. For Northland, overlap
falls from \(0.63\) with Auckland to below \(0.16\) with each of
Wellington--Wairarapa, Otago and Southland--Fiordland. Solar droughts
coincide more often across regions, particularly in winter. Shorter days
and lower sun angles reduce daily irradiance across both islands, so
regions can fall below the same fixed threshold even when cloud cover
differs. Waikato and Bay of Plenty--Central Plateau have the greatest
overlap for both wind and solar droughts. On days when either region
experiences solar drought, both are affected \(70\%\) of the time,
compared with \(26\%\) for Northland and Southland--Fiordland.

Compound droughts coincide less often between regions than wind or solar
droughts. Overlap tends to be higher among South Island regions and is
greatest between Otago and Southland--Fiordland, followed by Canterbury
and Otago. In the North Island, overlap is greatest between Waikato and
Bay of Plenty--Central Plateau. For each region and drought type,
Figure~\ref{fig:regional-dependence}g identifies the partners with the
highest and lowest overlap. For every
South Island region, either Northland or Auckland has the lowest overlap
for each drought type. This north--south contrast suggests scope for
geographic diversification.

\section{Discussion}
\label{sec:discussion}

\subsection{Grid resilience}

As wind and solar capacity expand rapidly in New Zealand's electricity system \citep{pimentelpincelli2025scaling,canessa2025hydro}, decisions on where to build renewable infrastructure may depend on more than site-level resource availability and grid-connection costs. Supporting a resilient grid also requires considering the frequency, duration and spatial extent of low-resource periods, as well as how wind and solar complement each other across regions \citep{jurasz2020review}. Our results help inform future infrastructure siting by showing how wind and solar drought risk varies across New Zealand. Annual wind-drought and solar-drought frequencies are generally negatively correlated, windier regions tend to experience fewer wind droughts and more solar droughts, whereas sunnier, calmer regions show the converse. This suggests that wind and solar are generally better suited to different parts of the country, where each faces lower local drought risk. Some regions, including Auckland and Northland, depart slightly from this pattern, with relatively few wind and solar droughts. However, wind speeds in both regions fall within the rated-power range for only 2--3\% of hours ( Figure~\ref{fig:operating}), highlighting that low drought frequency does not necessarily imply high generation potential.

New Zealand is a relatively small island nation with an electrically isolated grid, so a single synoptic weather system can reduce wind or solar generation across much of the country at once. By contrast, larger interconnected networks such as Europe \citep{li2021dunkelflaute} or the western United States \citep{rinaldi2021wind} can use cross-border transmission to offset regional deficits with surpluses elsewhere, so low-resource periods rarely affect all regions at the same time. Similar synoptic controls on widespread compound wind--solar droughts have also been reported in Australia \citep{richardson2023}. Despite New Zealand's small size, spreading generation across regions can still reduce some of this vulnerability. Pairwise drought co-occurrence is weakest between northern regions (Northland and Auckland) and Southland--Fiordland for wind, and between Northland and Southland--Fiordland for solar (Figure~\ref{fig:regional-dependence}d,e). As we have shown, existing operating wind and utility-scale solar farms are already located in areas with low local drought frequency, reflecting the importance of local resource availability in past siting decisions. Considering regional drought co-occurrence alongside local resource quality when siting future capacity, supported by adequate inter-regional and inter-island transmission, could help further smooth weather-driven variability. However, geographic diversification has limitations. Widespread and nationwide droughts still occur, although they are typically short-lived and rare for wind, more frequent for solar and extremely rare for compound droughts. This is consistent with European studies showing that regional diversification cannot eliminate extreme shortfalls \citep{vanderwiel2019meteorological, grochowicz2024using}. The duration of these events provides an indication of the timescales over which storage and other sources of flexibility may be valuable. Droughts affecting at least five regions persisted for up to 16~days for wind and 60~days for solar, highlighting the potential for prolonged periods of resource scarcity. Actual storage requirements, however, will depend on the generation mix, residual demand and available flexibility. In New Zealand, existing hydro reservoirs currently provide most of this multi-week buffer, so hydro management and additional long-duration storage or backup generation \citep{canessa2025hydro} will remain important as wind and solar generation continue to grow.

Finally, our study focuses only on renewable supply from a meteorological perspective rather than electricity demand, whereas the greatest stress on the grid occurs when low renewable output coincides with high demand \citep{kittel2024measuring}. For example, European studies show that winter cold spells under high-pressure systems can combine low wind and solar output with higher heating demand \citep{vanderwiel2019meteorological,mockert2023meteorological, grochowicz2024using}. Our winter composites show that widespread wind droughts tend to co-occur with cooler temperatures across both islands, while compound droughts are also cooler over the South Island. Weaker winds can therefore coincide with periods of high electricity demand for heating. By contrast, winter solar droughts typically occur under warmer, wetter conditions with increased northerly flow. Incorporating observed and projected electricity demand alongside meteorological supply in future analyses will be important for quantifying peak residual-demand risk. Although electricity demand in New Zealand has historically peaked in winter, rising air-conditioning use \citep{byrd2022air} and warmer summers may also increase summer peak demand during calm, multi-day heatwaves, as already seen in southeast Australia \citep{vincent2025wind}. Modelling photovoltaic output alongside heating and cooling demand under warmer conditions \citep{zegeer2025heat} would help identify when demand is likely to exceed renewable supply. The timing of these periods matters for storage, as studies of small islanded electricity systems using New Zealand data have shown \citep{mason2015islanded}.

\subsection{Dry-year risk and hydro storage}

New Zealand's electricity system relies heavily on hydroelectricity, which varies on longer timescales than wind or solar generation and is partly buffered by reservoir storage. However, hydro storage is still sensitive to rainfall deficits over multi-week to monthly timescales. As a result, the electricity system is vulnerable to low supply during so called 'dry years' \citep{mason2010renewable,suomalainen2015correlation} where electricity demand outstrips the capacity of hydro lake storage. Inflows into the major South Island hydro catchments are lowest in winter, due to precipitation being stored as snowpack, while national electricity demand reaches its annual peak. How wind and solar droughts align with this seasonal cycle is therefore directly relevant to security of supply. \citet{poletti2021understanding} showed that simulated New Zealand wind generation tends to be lower during low hydro-inflow years, particularly ahead of winter. Consistent with this, our results show that widespread wind droughts occur most frequently in autumn and winter and co-occur with lower rainfall and cooler temperatures. Weaker winds can therefore overlap with dry hydro-catchment conditions and elevated winter demand, forcing earlier drawdown of hydro lakes and reducing storage going into the winter peak.

Solar uptake in New Zealand currently accounts for only 2.2\% of total electricity generation, but is increasing rapidly \citep{mbie2026energy}. Greater solar capacity could modestly reduce hydro use during spring, summer and early autumn, but offers little buffer in winter, when South Island hydro inflows are lowest and solar droughts are longest and most widespread. This seasonal mismatch is consistent with New Zealand grid modelling showing that systems with a larger share of wind manage winter shortfalls better than those relying more on solar \citep{gholami2021wind}, mirroring multi-country findings for overall reliability \citep{tong2021geophysical}. Because grid-scale batteries linked to solar developments offer limited support over the multi-day to multi-week timescales of the droughts examined here, careful management of hydro reservoir levels during late summer and autumn remains essential to buffer winter shortfalls. Spreading future wind and solar capacity across regions can also help limit supply risk, as droughts rarely affect all regions simultaneously. Looking ahead, quantifying how often multi-day wind and solar droughts coincide with low hydro inflows will be important for assessing combined dry-year risk, particularly as projected warming reduces winter snowpack and alters winter and spring hydro inflows \citep{jobst2022hydroelectric,purdie2022modelling}.

\subsection{Limitations and future work}

Although NZRA provides the highest-resolution long-term atmospheric reanalysis currently available for New Zealand, our analysis evaluates meteorological resource availability rather than actual electricity generation. Realised wind and solar output depends on turbine hub heights, power curves, panel orientation, temperature effects, installed regional capacity, transmission limits and curtailment. Converting reanalysis wind speeds and irradiance into electricity generation typically requires bias correction and validation against observed plant output \citep{staffell2016using,pfenninger2016long}, which will be an important step in linking these drought climatologies directly to power-system models. Another important limitation of our study concerns the definition of resource droughts. Following \citet{richardson2023}, we use daily means and fixed year-round thresholds to identify sustained periods of low resource availability. The choice of averaging period and threshold affects which events are identified and how long they last; in particular, a fixed annual threshold concentrates solar droughts in winter, so compound droughts largely represent winter wind droughts occurring alongside seasonally low irradiance. For balancing electricity supply and demand within a day, hourly wind and solar lulls are also relevant (Supplementary Figure~S11).

 Future research could also examine the potential for offshore wind generation to reduce exposure to widespread onshore wind droughts. Offshore wind resources may be less correlated with onshore wind, and assessing how often wind droughts off the coasts of Taranaki and Waikato coincide with onshore droughts and low-rainfall periods would help establish whether offshore wind can help mitigate New Zealand's dry-year problem, where onshore low wind and low rainfall frequently occur together. Another direction for future research is to examine how large-scale climate modes influence wind and solar resource availability, drought frequency and electricity demand across New Zealand. For example, ENSO influences regional wind and rainfall patterns through changes in the prevailing atmospheric circulation \citep{ummenhofer2007interannual}. In Australia, large-scale climate modes influence drought frequency in some regions but provide little indication of when droughts will affect the entire grid \citep{richardson2023}. Similarly, ENSO and the Indian Ocean Dipole have little influence on residual demand across Australia's National Electricity Market \citep{richardson2026residual}. Assessing these relationships in New Zealand is challenging because the 29-year NZRA record captures relatively few events in each ENSO phase, and their regional impacts vary between events. Longer global reanalyses could help quantify these regional responses, while extending the NZRA would allow them to be examined over complex terrain.

The Southern Annular Mode and zonal wave 3 also influence New Zealand winds and rainfall, with effects that vary by season \citep{kidston2009hemispheric,jiang2013influence,ummenhofer2007interannual}. On shorter timescales, the Madden--Julian Oscillation influences the frequency of particular weather regimes over New Zealand during the extended summer \citep{fauchereau2016mjo}. Coupling these large-scale modes and circulation patterns with hydrological and snowpack-modelled runoff and inflows would help identify which conditions sustain compound hydro, wind and solar shortfalls across New Zealand.

Extending this framework to high-resolution climate projections would also help establish whether drought persistence, seasonal timing and inter-regional correlations change in a warmer climate, building on New Zealand studies of climate impacts on renewable electricity \citep{renwick2010effects,lafargue2025impact} and assessments of future energy-drought risk elsewhere \citep{perera2020quantifying,kapica2024potential}. Because our composites show that widespread wind, solar and compound droughts arise under distinct synoptic setups, more formally classifying these weather regimes \citep{kidson2000analysis,rampal2022objective} would provide a physical basis for assessing how their frequency and persistence may shift in future climate projections alongside changing electricity demand. On shorter timescales, recognising these characteristic synoptic patterns in operational weather forecasts could also provide practical qualitative indicators of impending widespread droughts, supporting earlier reservoir management and operational planning.

\section{Conclusions}

As wind and solar generation expand in Aotearoa New Zealand, the economic value and grid utility of new generation will depend partly on whether it can supply electricity when resources are low elsewhere. We used the 1.5-km New Zealand Reanalysis (NZRA) for 1990--2018 to characterise hourly wind and solar resources and identify daily wind, solar and compound droughts across 12 regions. We examined how often droughts occurred, how long they lasted, which regions experienced them together.

Regions with frequent solar droughts generally experienced fewer wind droughts. Wind droughts were most frequent in Bay of Plenty--Central Plateau and, at finer scales, in sheltered valleys and basins. Solar droughts were most frequent and lasted longest in Southland--Fiordland, where winter irradiance can remain below the national drought threshold for weeks. Existing operating wind farms and utility-scale solar farms generally occupy lower-drought locations than New Zealand land overall, with most sites falling within the lowest quarter of all land pixels. Widespread wind droughts, affecting at least five regions, occurred year-round and peaked in autumn and winter. Those affecting all 12 regions usually lasted one day. Widespread solar droughts peaked in winter, with the longest event affecting at least five regions on each of 60 consecutive days. 

Compound droughts also peaked in winter, but were comparatively rare, less widespread and much shorter-lived than wind or solar droughts. Widespread compound droughts occurred on a median of 9 days per winter, with the longest event lasting eight consecutive days, while nationwide 12-region compound droughts occurred on only four days in 29 years.

The atmospheric circulation and surface conditions during widespread winter droughts generally arise under opposing weather regimes for wind and solar. Widespread wind droughts typically occur under higher-than-normal pressure, with higher shortwave radiation, cooler temperatures and drier-than-normal conditions. By contrast, widespread solar droughts typically occur under lower-than-normal pressure and increased northerly flow, bringing near- or slightly above-normal winds alongside warmer, wetter conditions. Widespread compound droughts typically occur under high pressure centred south of New Zealand and anomalous easterly flow, combining weak winds with cooler, drier conditions over the South Island during the winter solar minimum. The frequent co-occurrence of widespread wind and compound droughts with cooler, drier conditions is consistent with earlier findings linking low wind generation to dry-year hydro risk \citep{poletti2021understanding} and highlights the potential for supply shortfalls to overlap with elevated winter demand.

Daily wind anomalies were strongly correlated between neighbouring regions such as Auckland and Waikato, and virtually uncorrelated between Northland and Southland--Fiordland. Solar irradiance anomalies also tended to vary together in neighbouring regions, but were weakly negatively correlated between Gisborne--Hawke's Bay and Southland--Fiordland in all four seasons. Wind and solar droughts coincided most often between Waikato and Bay of Plenty--Central Plateau. For every South Island region, either Northland or Auckland had the least overlap for each drought type. 

Our results show where new wind and solar generation could complement the existing fleet and reduce exposure to droughts affecting several regions at once. Additional wind generation in Northland could complement wind farms in Southland, while solar generation in Gisborne--Hawke's Bay could help offset day-to-day variations in solar output in Southland--Fiordland. Examining these events alongside records of electricity demand, hydro inflows and reservoir storage would help identify when additional storage, flexible generation or demand management would be most valuable.

\section*{Data and code availability}

ERA5 reanalysis fields are publicly available through the Copernicus Climate Change Service Climate Data Store \citep{hersbach2020}. Operating generation fleet records were obtained from the New Zealand Electricity Authority \citep{electricityauthorityfleet}, urban place coordinates from the Land Information New Zealand (LINZ) New Zealand Gazetteer, and subnational population estimates from Stats~NZ. All processing, analysis and figure-generation scripts, together with the site coordinate CSV tables used in this study, are publicly available at \url{https://github.com/nram812/Climatology-of-compound-wind-and-solar-resource-droughts-across-Aotearoa-New-Zealand}.

\section*{Acknowledgements}

The authors acknowledge funding from the Ministry of Business, Innovation and Employment (MBIE) through the Strategic Science Investment Fund and Smart Ideas contract NIWA2504. We also acknowledge the teams that developed and maintained NZRA and the public electricity datasets used to describe operating infrastructure.

\section*{Competing interests}
The author declares no competing interests.

\bibliographystyle{cas-model2-names}
\bibliography{references}
\label{MainLastPage}

\clearpage


\section*{Supplementary material}

# Supplementary material for: High-resolution climatology of compound wind and solar resource droughts across Aotearoa New Zealand


Neelesh Rampal[a,*], Jono Conway[a], Nava Fedaeff[a], Amir A. S. Pirooz[a], Tristan Meyers[a], Peter B. Gibson[a], Doug Richardson[b,c], Alexander Geddes[a] and Joshu Mountjoy[a]

[a] *Earth Sciences New Zealand, New Zealand*
[b] *ARC Centre of Excellence for 21st Century Weather, University of New South Wales, Sydney, Australia*
[c] *Climate Change Research Centre, University of New South Wales, Sydney, Australia*


## OVERVIEW


Region numbers and abbreviations follow the reporting-region key in Figure 3 of the main text. Unless stated otherwise, national drought thresholds were calculated by pooling daily area-weighted means across all 12 reporting regions over 1990–2018 and taking the 25th percentile separately for 100-m wind speed ($3.81\ \mathrm{m\,s^{-1}}$) and 24-hour mean surface downward shortwave irradiance ($89.0\ \mathrm{W\,m^{-2}}$); compound droughts are days on which both conditions occur.


## Contents

- Tables S1–S4 list NZRA–VCSN comparison locations, wind-farm and utility-scale solar locations, hydroelectric context schemes, and 32 New Zealand urban areas with populations above 20,000 (CSV site tables and all figure scripts are archived at https://github.com/nram812/Climatology-of-compound-wind-and-solar-resource-droughts-across-Aotearoa-New-Zealand).
- Figures S1–S8 locate the sites and compare NZRA with VCSN.
- Figures S9–S13 show site resources, seasonal cycles of wind, solar radiation and rainfall, operating conditions and variability.
- Figures S14–S21 show annual and record longest spell lengths, site drought frequency, widespread circulation composites, Southland capacity-factor spells and drought extent.
- Figure S22 shows seasonal inter-regional correlations.


*Corresponding author.
neelesh.rampal@earthsciences.nz (N. Rampal)

## Table S1. NZRA–VCSN comparison locations

Coordinates are signed decimal degrees (WGS84). For wind-farm locations, target coordinates give the turbine-array medoid extracted from Land Information New Zealand (LINZ)-derived mapping; for high-elevation and urban diagnostic points, target coordinates give the fixed diagnostic target. NZRA cell centre gives the sampled 1.5-km land cell, and elevation is the VCSN grid elevation in metres. *High-elevation points are compared in Figures S5–S6. Station coverage is sparse at high elevations, and NZRA and VCSN can represent different elevations at the same location.

| Location | Group | Target lat | Target lon | NZRA cell centre | VCSN elev. (m) |
| --- | --- | --- | --- | --- | --- |
| Harapaki | wind farm | -39.187 | 176.709 | -39.189, 176.715 | 731 |
| Kaiwera Downs | wind farm | -46.225 | 169.021 | -46.223, 169.020 | 308 |
| Te Āpiti | wind farm | -40.298 | 175.808 | -40.297, 175.811 | 298 |
| Tararua (I–III) | wind farm | -40.345 | 175.777 | -40.350, 175.783 | 218 |
| Central Plateau high country* | high elevation | -39.280 | 175.560 | -39.284, 175.554 | 2473 |
| Tararua Range* | high elevation | -40.860 | 175.420 | -40.864, 175.419 | 1184 |
| Central Southern Alps* | high elevation | -43.600 | 170.140 | -43.604, 170.141 | 2169 |
| Fiordland high country* | high elevation | -45.310 | 167.460 | -45.305, 167.454 | 664 |
| Auckland | urban | -36.850 | 174.760 | -36.854, 174.757 | 74 |
| Hamilton | urban | -37.790 | 175.280 | -37.785, 175.284 | 20 |
| Wellington | urban | -41.290 | 174.780 | -41.295, 174.785 | 68 |
| Christchurch | urban | -43.530 | 172.630 | -43.536, 172.625 | 4 |
| Dunedin | urban | -45.880 | 170.500 | -45.886, 170.505 | 150 |

## Table S2. Wind-farm and utility-scale solar extraction locations

Coordinates are signed decimal degrees (latitude, longitude), and site names link directly to operator or project information pages. Operating wind and utility-scale solar assets were compiled from Electricity Authority generation datasets (Existing Generation Fleet), supplemented with commercial wind farms and embedded utility-scale solar plants (≥1 MW, including Rosedale Floating Solar). Because Electricity Authority network supply point records report grid-connection substation (POC) coordinates rather than physical plant footprints for several assets, site coordinates were extracted from Land Information New Zealand (LINZ)-derived mapping and public project records. While on-site POCs agree closely with plant footprints (for example Harapaki, West Wind and Te Herenga o Te Rā, all within 3 km), other assets connect to distant substations (for example Te Uku lies 22.5 km from Te Kowhai POC, Mahinerangi 47.1 km from Halfway Bush POC, White Hill 62.8 km from North Makarewa POC, and Pukenui 90.5 km from Kaikohe POC). Capacities report maximum installed AC capacity (MW, consistent with Electricity Authority records); for utility-scale solar farms, DC panel peak capacity (MWp) is shown in parentheses where publicly reported. Complete site tables and source URLs are available in `data/nz_renewable_sites.csv` in the accompanying GitHub repository. NZRA coordinates give the centre of the sampled 1.5-km land cell.

| Site | Resource | Region | MW (MWp) | Site location | NZRA cell centre |
| --- | --- | --- | ---: | --- | --- |
| Kaiwaikawe | Wind | R01 | 77 | -35.8693, 173.7114 | -35.868, 173.718 |
| Te Uku | Wind | R03 | 64.4 | -37.8845, 174.9767 | -37.880, 174.974 |
| Harapaki | Wind | R05 | 176 | -39.1866, 176.7086 | -39.190, 176.715 |
| Waipipi [a] | Wind | R06 | 133 | -39.7952, 174.5465 | -39.797, 174.542 |
| Te Āpiti | Wind | R07 | 90.8 | -40.2977, 175.8077 | -40.297, 175.810 |
| Tararua (I–III) | Wind | R07 | 161 | -40.3447, 175.7770 | -40.350, 175.783 |
| Te Rere Hau [b] | Wind | R07 | 48.5 | -40.3892, 175.7340 | -40.391, 175.730 |
| Turitea | Wind | R07 | 222 | -40.4362, 175.6984 | -40.431, 175.702 |
| Mill Creek | Wind | R07 | 59.8 | -41.2004, 174.7403 | -41.201, 174.744 |
| West Wind | Wind | R07 | 142.6 | -41.2685, 174.6787 | -41.269, 174.677 |
| Hau Nui | Wind | R07 | 8.7 | -41.3747, 175.4729 | -41.377, 175.473 |
| Weld Cone | Wind | R08 | 0.8 | -41.8454, 174.1621 | -41.849, 174.163 |
| Lulworth | Wind | R08 | 1 | -41.8901, 174.1242 | -41.889, 174.123 |
| Horseshoe Bend | Wind | R11 | 2.3 | -45.5439, 169.5057 | -45.548, 169.506 |
| White Hill | Wind | R12 | 58 | -45.7440, 168.2692 | -45.751, 168.264 |
| Mahinerangi [c] | Wind | R11 | 36 | -45.7716, 169.8795 | -45.778, 169.884 |
| Mount Stuart | Wind | R12 | 7.7 | -46.0534, 169.7754 | -46.047, 169.776 |
| Kaiwera Downs | Wind | R12 | 198 | -46.2255, 169.0214 | -46.223, 169.020 |
| Flat Hill [d] | Wind | R12 | 6.8 | -46.5802, 168.2835 | -46.574, 168.318 |
| Pukenui | Utility solar | R01 | 17.2 (20.8) | -34.8183, 173.1106 | -34.816, 173.111 |
| Kohirā (Kaitāia) | Utility solar | R01 | 24 (33.3) | -35.0817, 173.2194 | -35.086, 173.219 |
| Twin Rivers | Utility solar | R01 | 24 (31) | -35.1386, 173.3515 | -35.139, 173.353 |
| Puna Komaru | Utility solar | R01 | 18 (20) | -35.7650, 174.2060 | -35.761, 174.204 |
| Ruakākā Energy Park | Utility solar | R01 | 130 (130) | -35.8485, 174.4767 | -35.855, 174.474 |

## Table S2. Wind-farm and utility-scale solar extraction locations (continued)

| Site | Resource | Region | MW (MWp) | Site location | NZRA cell centre |
|---|---|---|---|---|---|
| Papareireiā (Maungaturoto) | Utility solar | R01 | 17.6 (21) | -36.0903, 174.3472 | -36.084, 174.352 |
| Te Puna Mauri ō Omaru (Ruawai) | Utility solar | R01 | 16.8 (20) | -36.1154, 174.0267 | -36.111, 174.029 |
| Rosedale Floating Solar | Utility solar | R02 | 1 (1.04) | -36.7459, 174.7163 | -36.746, 174.717 |
| Pāmu Rā ki Whitianga [e] | Utility solar | R02 | 23.8 (33) | -36.8511, 175.6644 | -36.854, 175.662 |
| Ardmore Solar Farm | Utility solar | R02 | 10 (14) | -37.0361, 175.0014 | -37.029, 175.000 |
| Rangimārie (Kopuku) [f] | Utility solar | R03 | 10 (12.3) | -37.2764, 175.1687 | -37.273, 175.163 |
| Taiohi (Rangiriri) | Utility solar | R03 | 22.4 (33) | -37.4408, 175.1323 | -37.434, 175.136 |
| Tauhei [g] | Utility solar | R03 | 147 (202) | -37.5877, 175.7145 | -37.583, 175.716 |
| Matangi (Cambridge) | Utility solar | R03 | 30 (30) | -37.8122, 175.4361 | -37.812, 175.433 |
| Omeheu (Edgecumbe) | Utility solar | R04 | 28.7 (38) | -37.9802, 176.8549 | -37.974, 176.850 |
| Rangitāiki (Edgecumbe) [h] | Utility solar | R04 | 24 (32.4) | -37.9966, 176.8088 | -38.002, 176.809 |
| Te Herenga o Te Rā (Waiotahe) | Utility solar | R04 | 33 (42) | -38.0276, 177.1825 | -38.029, 177.188 |
| Kapuni Solar Plant | Utility solar | R06 | 2 (2.1) | -39.4822, 174.1717 | -39.486, 174.177 |
| Dannevirke [i] | Utility solar | R07 | 19 (23) | -40.1941, 176.0363 | -40.188, 176.040 |
| Kōwhai Park (Christchurch) | Utility solar | R10 | 150 (168) | -43.4935, 172.5131 | -43.496, 172.516 |
| Lauriston | Utility solar | R10 | 47 (63) | -43.7310, 171.7894 | -43.725, 171.788 |
| Clandeboye | Utility solar | R10 | 24 (27.7) | -44.1908, 171.4089 | -44.184, 171.410 |

[a] Waipipi: 133 MW nameplate (31 × 4.3 MW turbines, Electricity Authority register); Mercury’s webpage lists 113 MW maximum capacity. [b] Te Rere Hau: 48.5 MW existing; repowering consented up to 172 MW. [c] Mahinerangi: 36 MW Stage 1; Stage 2 expansion (Puke Kapo Hau, 192 MW, 40 turbines) under construction. [d] Flat Hill: capacity reference from The Wind Power. [e] Pāmu Rā ki Whitianga: 23.8 MWac / 33 MWp (New Energy reports about 49 GWh annual generation). [f] Rangimārie (Kopuku): coordinates (385 Coalfields Rd) obtained from the EPA landscape assessment report. [g] Tauhei: 147 MWac in Electricity Authority register (150 MWac / 202 MWp developer rating); planned extension under Fast-track consenting. [h] Rangitāiki (Edgecumbe): Genesis Energy’s separate 136 MW Tihori (Edgecumbe) solar farm is new infrastructure under construction and is not included in this analysis. [i] Dannevirke: 19 MWac / 23 MWp Stage 1; a larger expansion is planned nearby. Additional project references: Kohirā, Papareireiā, Taiohi, and Clandeboye.

## Table S3. Hydroelectric context extraction locations

Hydroelectric schemes used as rainfall context in Figure 3a and Supplementary Figures S1, S9 and S10 ($n = 31$); scheme names link to operator asset pages. Starting from the Electricity Authority generation fleet, duplicate substation entries (Arapuni and Roxburgh) were merged, Pātea (missing coordinates in the network supply point table) was restored, and closely spaced same-river cascade stations within 10 km were grouped into single representative scheme locations (Waipāpa–Whakamaru, Ātiamuri–Ōhakuri, Waikaremoana, Ōhau A–C, Aviemore–Waitaki and Waipori 1A–4). As with wind and solar sites, distant substation POCs (for example Wheao & Flaxy 62.0 km from Rotorua, Cobb 49.7 km from Stoke, Highbank 41.3 km from Ashburton and Teviot 39.8 km from Clyde) were replaced with physical powerhouse coordinates from LINZ-derived mapping. Point rainfall is shown solely as hydro-climatological context rather than catchment-wide inflow.

| Hydroelectric scheme | Region | MW | Powerhouse location | NZRA cell centre |
| --- | --- | ---: | --- | --- |
| Kaimai (Ruahihi–Lloyd Mandeno) | R04 | 42 | -37.8208, 176.0411 | -37.826, 176.040 |
| Karāpiro | R03 | 112.5 | -37.9244, 175.5394 | -37.920, 175.541 |
| Arapuni | R03 | 191 | -38.0714, 175.6439 | -38.069, 175.649 |
| Matahina | R04 | 80 | -38.1140, 176.8141 | -38.109, 176.809 |
| Aniwhenua | R04 | 25 | -38.3084, 176.7910 | -38.312, 176.796 |
| Maraetai (Waipāpa–Whakamaru) | R04 | 538 | -38.3518, 175.7437 | -38.352, 175.743 |
| Ātiamuri–Ōhakuri | R04 | 186 | -38.4002, 176.0557 | -38.407, 176.054 |
| Aratiatia | R04 | 78 | -38.6158, 176.1422 | -38.623, 176.148 |
| Wheao & Flaxy | R04 | 24 | -38.6334, 176.5780 | -38.636, 176.580 |
| Waikaremoana (Kaitawa–Piripaua) | R05 | 140 | -38.8068, 177.1508 | -38.812, 177.147 |
| Tokaanu | R04 | 242 | -38.9815, 175.7695 | -38.987, 175.770 |
| Rangipo | R04 | 120 | -39.1532, 175.8373 | -39.149, 175.837 |
| Pātea | R06 | 34.5 | -39.5464, 174.5673 | -39.541, 174.569 |
| Mangahao | R07 | 42 | -40.5767, 175.4502 | -40.580, 175.446 |
| Cobb | R08 | 32 | -41.0863, 172.7322 | -41.093, 172.732 |
| Branch River (Argyle) | R08 | 12 | -41.6707, 173.2033 | -41.673, 173.205 |
| Kūmara | R09 | 10 | -42.6360, 171.1953 | -42.632, 171.194 |
| Coleridge | R09 | 40 | -43.3641, 171.5272 | -43.361, 171.531 |
| Highbank | R10 | 28 | -43.5732, 171.7355 | -43.577, 171.734 |
| Takapō A | R11 | 25 | -44.0138, 170.4605 | -44.009, 170.464 |
| Takapō B | R11 | 160 | -44.1227, 170.2120 | -44.117, 170.208 |
| Ōhau A–C | R11 | 688 | -44.2995, 170.1127 | -44.306, 170.113 |
| Benmore | R11 | 540 | -44.5658, 170.1968 | -44.562, 170.195 |
| Aviemore–Waitaki | R11 | 315 | -44.6735, 170.3906 | -44.670, 170.397 |
| Roaring Meg | R11 | 12 | -45.0015, 169.0700 | -45.008, 169.074 |
| Clyde | R11 | 432 | -45.1801, 169.3063 | -45.184, 169.304 |
| Paerau Gorge | R11 | 12.5 | -45.3487, 169.9446 | -45.346, 169.938 |
| Roxburgh | R11 | 328 | -45.4763, 169.3226 | -45.480, 169.317 |
| Manapōuri | R12 | 802 | -45.5211, 167.2779 | -45.521, 167.279 |
| Teviot | R11 | 22 | -45.5380, 169.3228 | -45.535, 169.317 |
| Waipori (1A–4) | R11 | 100 | -45.9055, 169.9855 | -45.899, 169.992 |

## Table S4. New Zealand urban areas with population above 20,000

New Zealand urban areas with estimated resident population greater than 20,000 ($n = 32$; Stats NZ subnational population estimates, June 2026) used to represent spatially varied urban and distributed-solar conditions in Figure 5 and Supplementary Figures S1, S10, S12 and S15. Coordinates and official place identifiers are taken from the Land Information New Zealand (LINZ) New Zealand Gazetteer (https://gazetteer.linz.govt.nz) and archived in `data/nz_cities_towns.csv` in the accompanying GitHub repository; Hibiscus Coast is represented by its main urban centre, Whangaparāoa (LINZ ID 48115).

| Urban area | Pop. (2026) | Region | LINZ ID | LINZ location | NZRA cell centre |
| --- | ---: | --- | ---: | --- | --- |
| Whangārei | 56,000 | R01 | 48143 | -35.7247, 174.3196 | -35.720, 174.326 |
| Hibiscus Coast | 69,400 | R02 | 48115 | -36.6349, 174.7480 | -36.638, 174.758 |
| Auckland | 1,568,800 | R02 | 15829 | -36.8525, 174.7622 | -36.854, 174.758 |
| Pukekohe | 29,400 | R02 | 37042 | -37.2031, 174.9043 | -37.205, 174.906 |
| Tauranga | 162,100 | R04 | 41932 | -37.6787, 176.1673 | -37.678, 176.161 |
| Hamilton | 193,000 | R03 | 22102 | -37.7808, 175.2729 | -37.785, 175.270 |
| Cambridge | 23,100 | R03 | 17764 | -37.8915, 175.4686 | -37.894, 175.473 |
| Rotorua | 58,800 | R04 | 38867 | -38.1375, 176.2524 | -38.136, 176.256 |
| Gisborne | 37,700 | R05 | 21352 | -38.6619, 178.0190 | -38.663, 178.025 |
| Taupō | 27,200 | R04 | 41913 | -38.6862, 176.0710 | -38.690, 176.067 |
| New Plymouth | 59,900 | R06 | 32238 | -39.0560, 174.0832 | -39.054, 174.083 |
| Napier | 66,300 | R05 | 32121 | -39.4926, 176.9142 | -39.486, 176.917 |
| Hastings | 49,900 | R05 | 22316 | -39.6390, 176.8465 | -39.635, 176.850 |
| Whanganui | 42,800 | R06 | 7006 | -39.9330, 175.0280 | -39.932, 175.028 |
| Palmerston North | 80,900 | R07 | 35161 | -40.3557, 175.6166 | -40.350, 175.622 |
| Levin | 20,400 | R07 | 26477 | -40.6204, 175.2852 | -40.620, 175.284 |
| Paraparaumu | 30,100 | R07 | 35448 | -40.9064, 175.0073 | -40.904, 175.014 |
| Masterton | 22,600 | R07 | 29028 | -40.9519, 175.6613 | -40.958, 175.662 |
| Upper Hutt | 44,600 | R07 | 45237 | -41.1245, 175.0690 | -41.120, 175.068 |
| Porirua | 60,000 | R07 | 36542 | -41.1360, 174.8376 | -41.133, 174.839 |
| Lower Hutt | 113,600 | R07 | 26940 | -41.2087, 174.9062 | -41.215, 174.906 |
| Nelson | 50,600 | R08 | 32186 | -41.2735, 173.2824 | -41.269, 173.286 |
| Wellington | 207,300 | R07 | 54686 | -41.2856, 174.7767 | -41.282, 174.771 |
| Richmond | 20,100 | R08 | 38469 | -41.3392, 173.1855 | -41.336, 173.191 |
| Blenheim | 29,600 | R08 | 16826 | -41.5123, 173.9579 | -41.511, 173.961 |
| Christchurch | 410,900 | R10 | 18448 | -43.5310, 172.6363 | -43.536, 172.638 |
| Rolleston | 36,300 | R10 | 38754 | -43.5907, 172.3790 | -43.590, 172.381 |
| Ashburton | 21,600 | R10 | 15776 | -43.9054, 171.7448 | -43.901, 171.747 |
| Timaru | 29,000 | R10 | 44066 | -44.3984, 171.2552 | -44.401, 171.261 |
| Queenstown | 29,000 | R12 | 37643 | -45.0323, 168.6615 | -45.035, 168.655 |
| Dunedin | 102,400 | R11 | 20040 | -45.8743, 170.5035 | -45.872, 170.505 |
| Invercargill | 50,900 | R12 | 23532 | -46.4287, 168.3616 | -46.425, 168.345 |

# 1. Evaluation sites and NZRA–VCSN comparisons

Figure S2 compares national climatologies of wind speed, temperature, rainfall and downward shortwave radiation. Throughout the supplementary evaluation, VCSN rainfall uses the bias-corrected rainfall product, which better represents high-elevation precipitation (Tait et al., 2012). Figures S3 and S4 compare daily conditions across all four variables at four wind-farm locations in 2011 and 2013: Harapaki in Hawke's Bay, Kaiwera Downs in eastern Southland, and Te Āpiti and Tararua (I–III) near the Manawatū Gorge. Figures S5 and S6 cover the Central Plateau, Tararua Range, central Southern Alps and Fiordland high country. Figures S7 and S8 show Auckland, Hamilton, Wellington, Christchurch and Dunedin. Figure S1 maps these locations. VCSN interpolates station observations to a grid at approximately 5-km spacing (Tait et al., 2006; Tait et al., 2012).

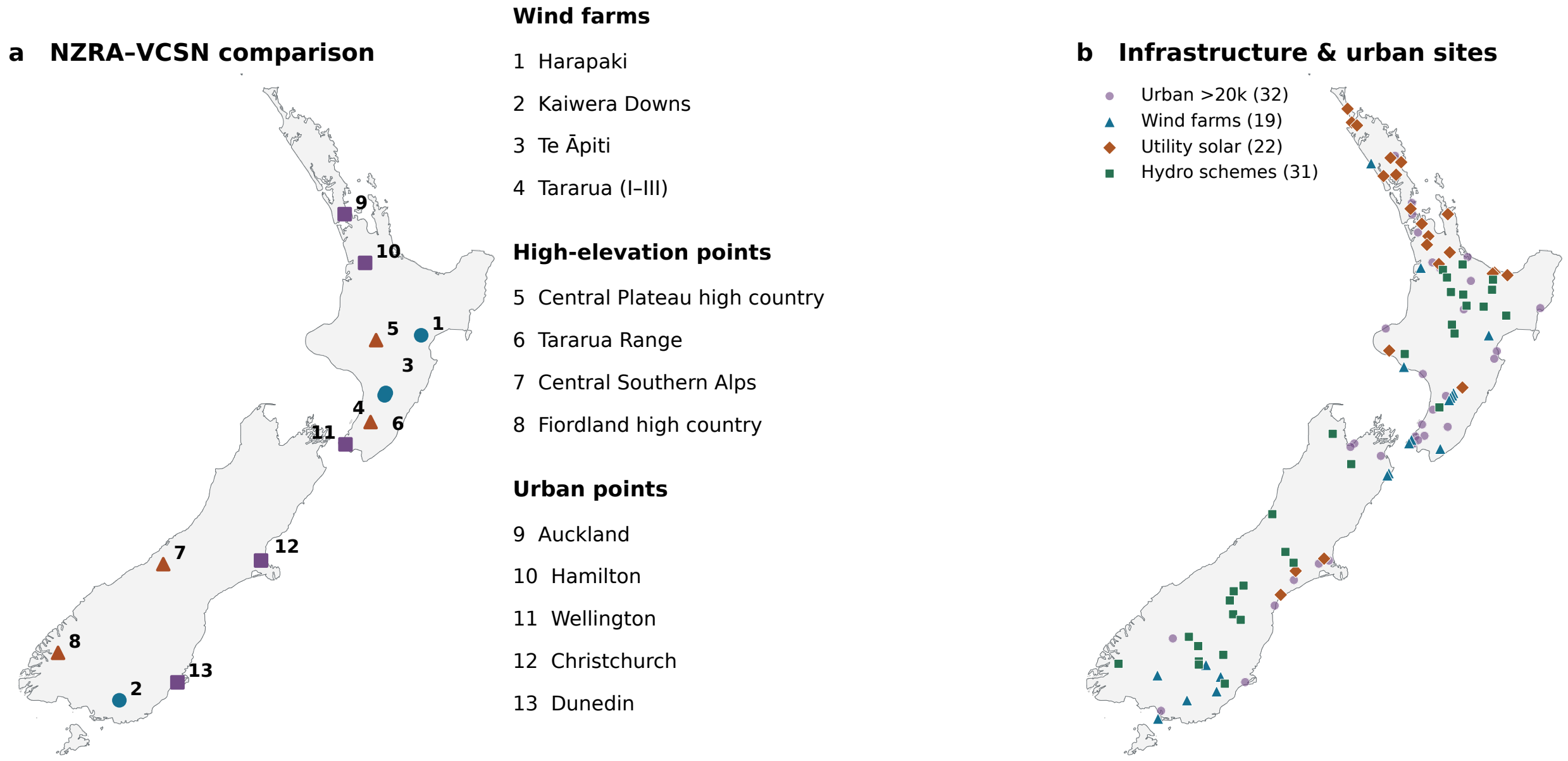



**Figure S1:** Locations used in the NZRA–VCSN comparisons and site climatologies. (a) Numbers identify the four wind farms, four high-elevation diagnostic points and five urban locations in Figures S3–S8. Figure S2 covers the national land grid. (b) Operating wind farms (19), utility-scale solar farms (22), hydroelectric schemes (31) and 32 New Zealand urban areas with populations above 20,000 from Stats NZ estimates and the Land Information New Zealand (LINZ) New Zealand Gazetteer.

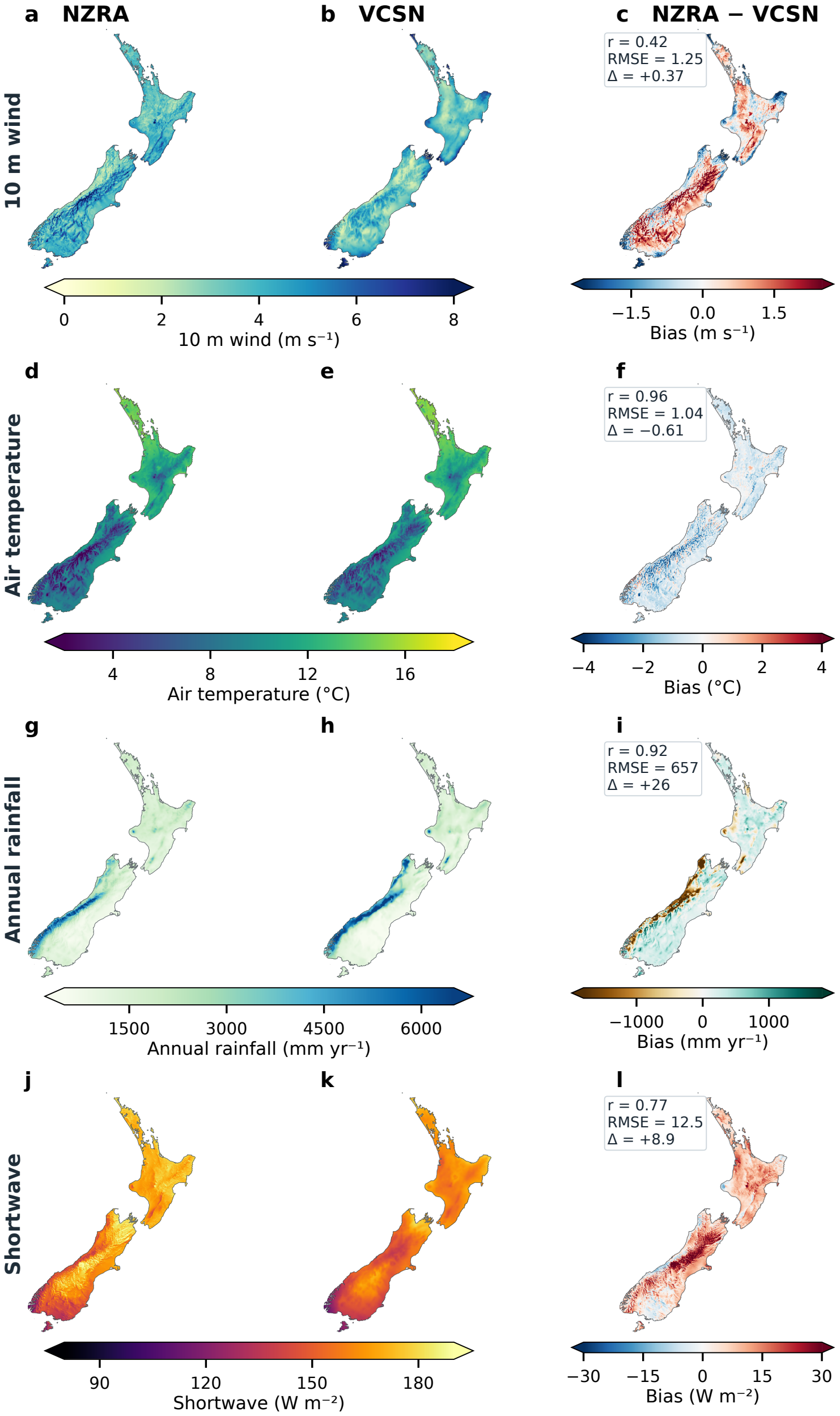


**Figure S2:** NZRA climatology evaluated against VCSN over 1990–2018. Rows show 10-m wind speed, daily mean air temperature, annual rainfall (using bias-corrected VCSN rainfall to better represent high-elevation precipitation) and 24-hour mean downward shortwave radiation. Columns show NZRA, VCSN interpolated to the NZRA land grid, and NZRA minus VCSN. Inset boxes on the bias column report spatial (pattern) Pearson correlation ($r$), root-mean-square error (RMSE) and mean bias ($\Delta$, NZRA minus VCSN) computed across all 158,932 common NZRA land cells (stacking spatial grid points into a single dimension). VCSN climatologies were calculated on the native VCSN grid before bilinear interpolation, using the nearest finite VCSN land value only where a coastal stencil was incomplete.

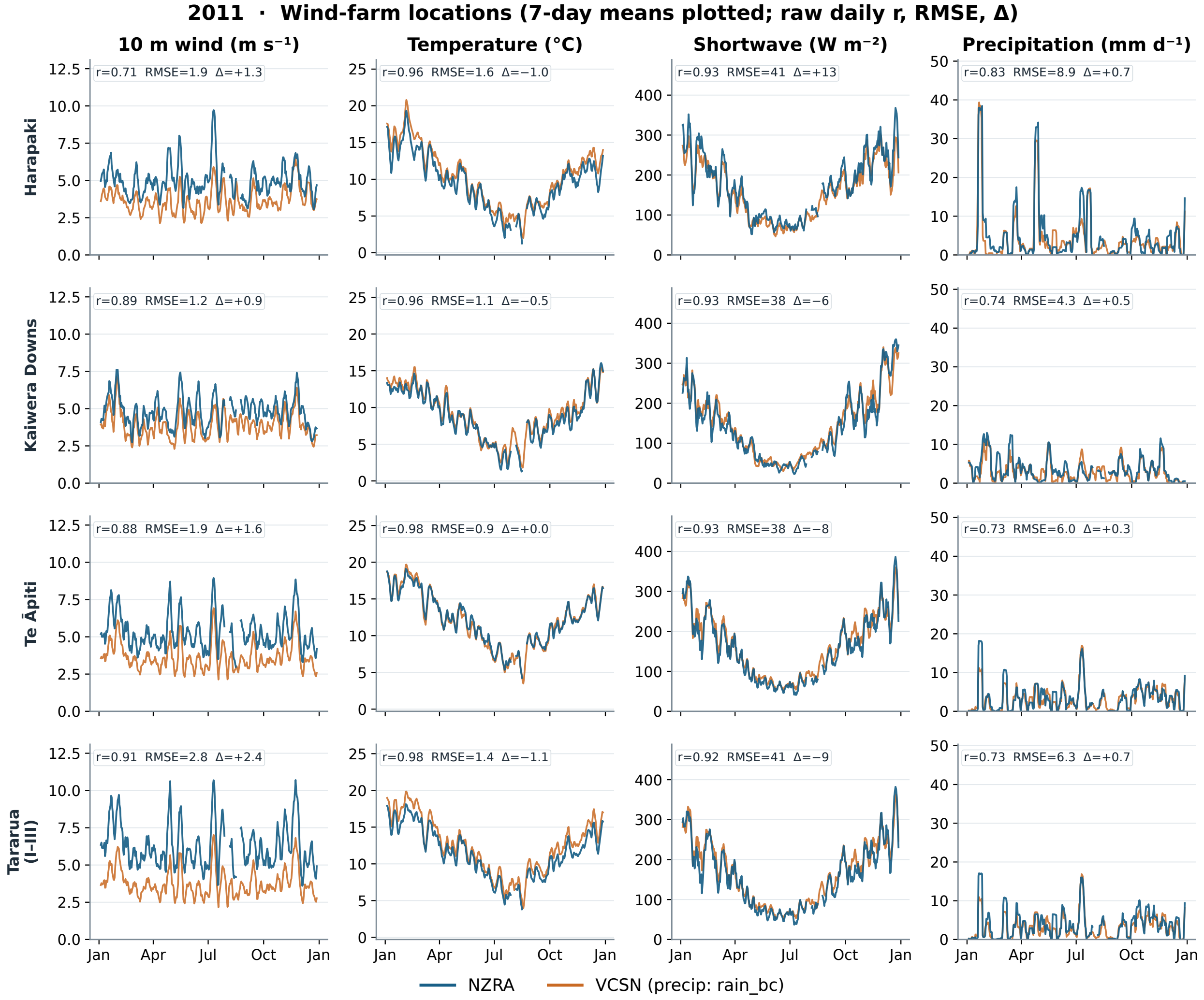


**Figure S3:** Seven-day centred means of daily 10-m wind speed, air temperature, downward shortwave radiation and bias-corrected precipitation from NZRA and VCSN at four wind-farm locations during 2011 (including sites commissioned after 2011). NZRA values are taken from the nearest valid land cell to each turbine-array medoid, and VCSN fields are bilinearly interpolated to the NZRA cell centres (using the nearest finite VCSN land value where a coastal stencil is incomplete). Annotations report raw daily Pearson correlation ($r$), RMSE and mean bias ($\Delta$, NZRA minus VCSN).

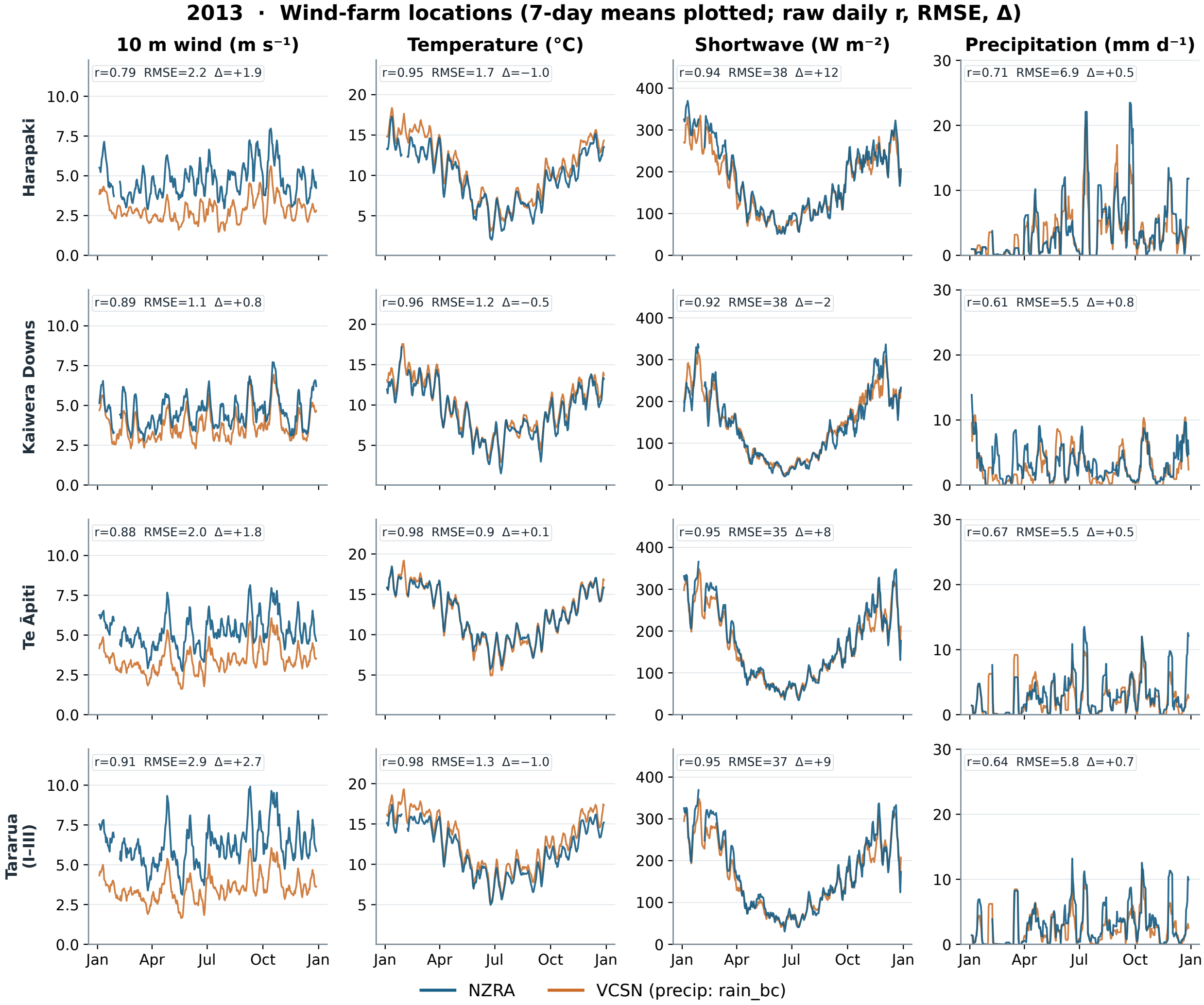


**Figure S4:** As Figure S3, but for 2013 at Harapaki (39.19°S, 176.71°E), Kaiwera Downs (46.23°S, 169.02°E), Te Āpiti (40.30°S, 175.81°E) and Tararua (I–III; 40.34°S, 175.78°E). Lines show seven-day centred means; inset statistics report raw daily $r$, RMSE and mean bias ($\Delta$).

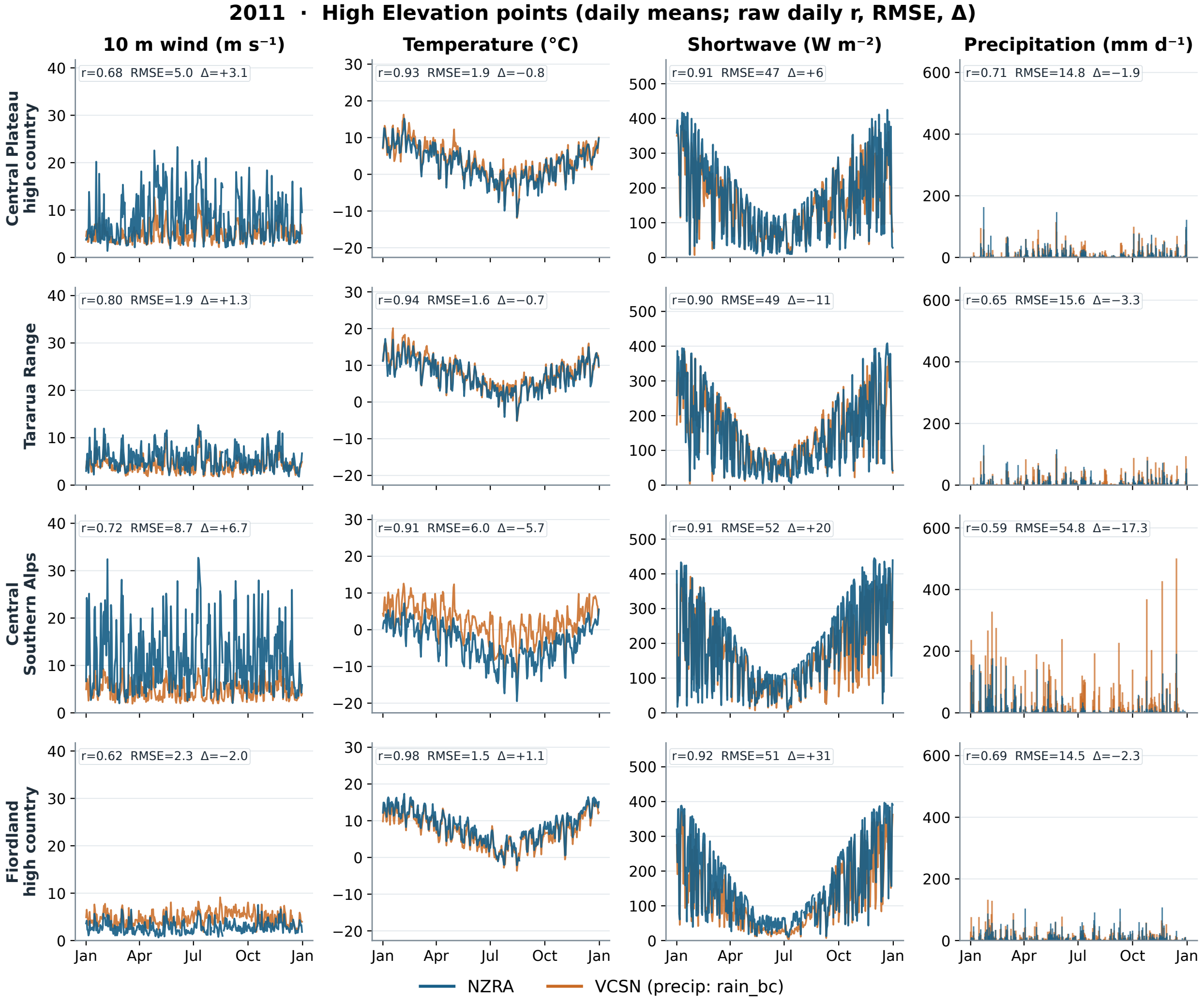


**Figure S5:** Raw daily NZRA and VCSN 10-m wind speed, air temperature, downward shortwave radiation and bias-corrected precipitation at selected high-elevation diagnostic points during 2011. Annotations report raw daily Pearson correlation ($r$), RMSE and mean NZRA-minus-VCSN difference ($\Delta$). The points are neither observing stations nor renewable-energy assets. Differences reflect mismatched grid elevation and limited observational constraint on station-interpolated VCSN fields in complex terrain.

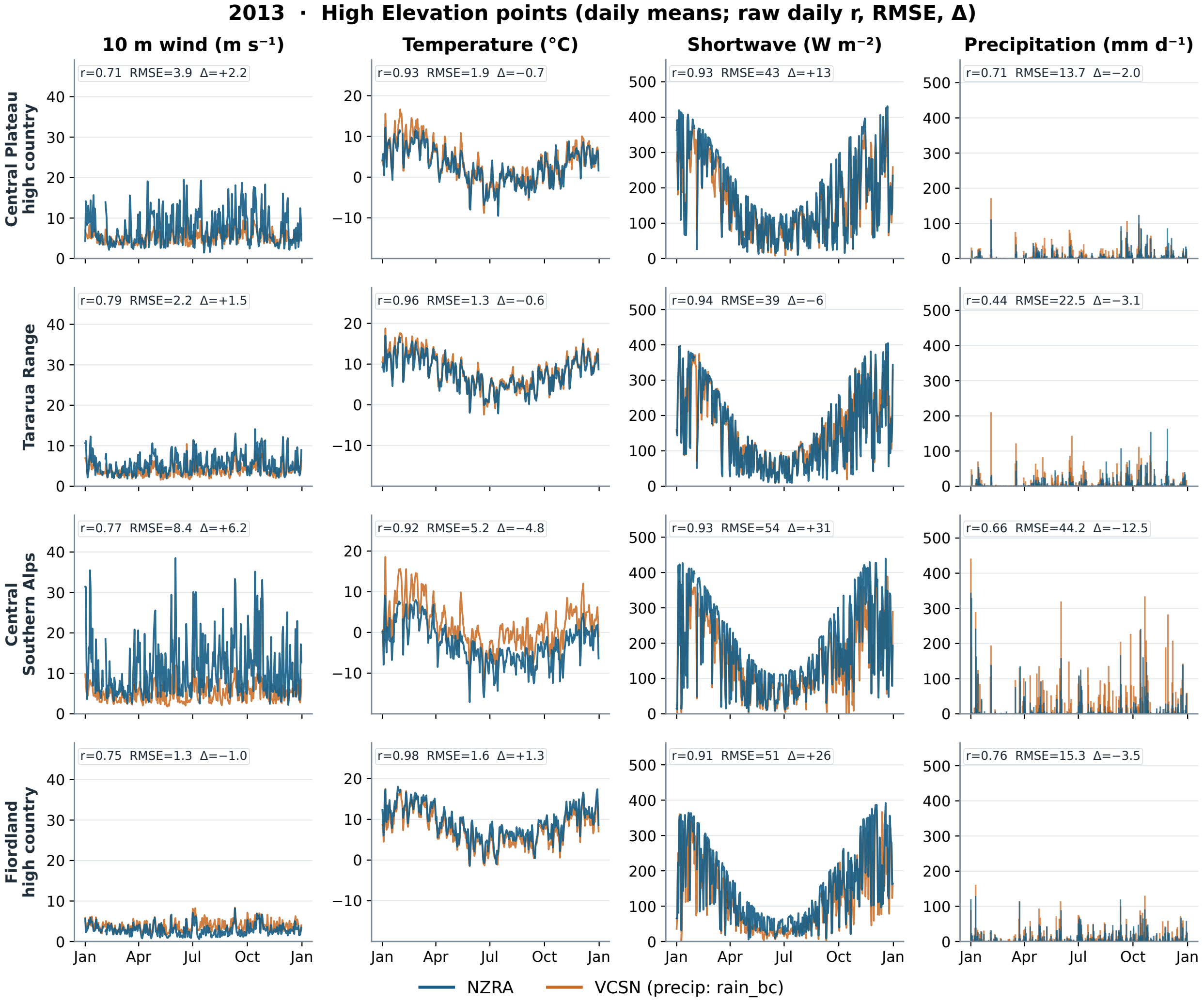



**Figure S6:** As Supplementary Figure S5, but for 2013. Daily values are shown without temporal smoothing.

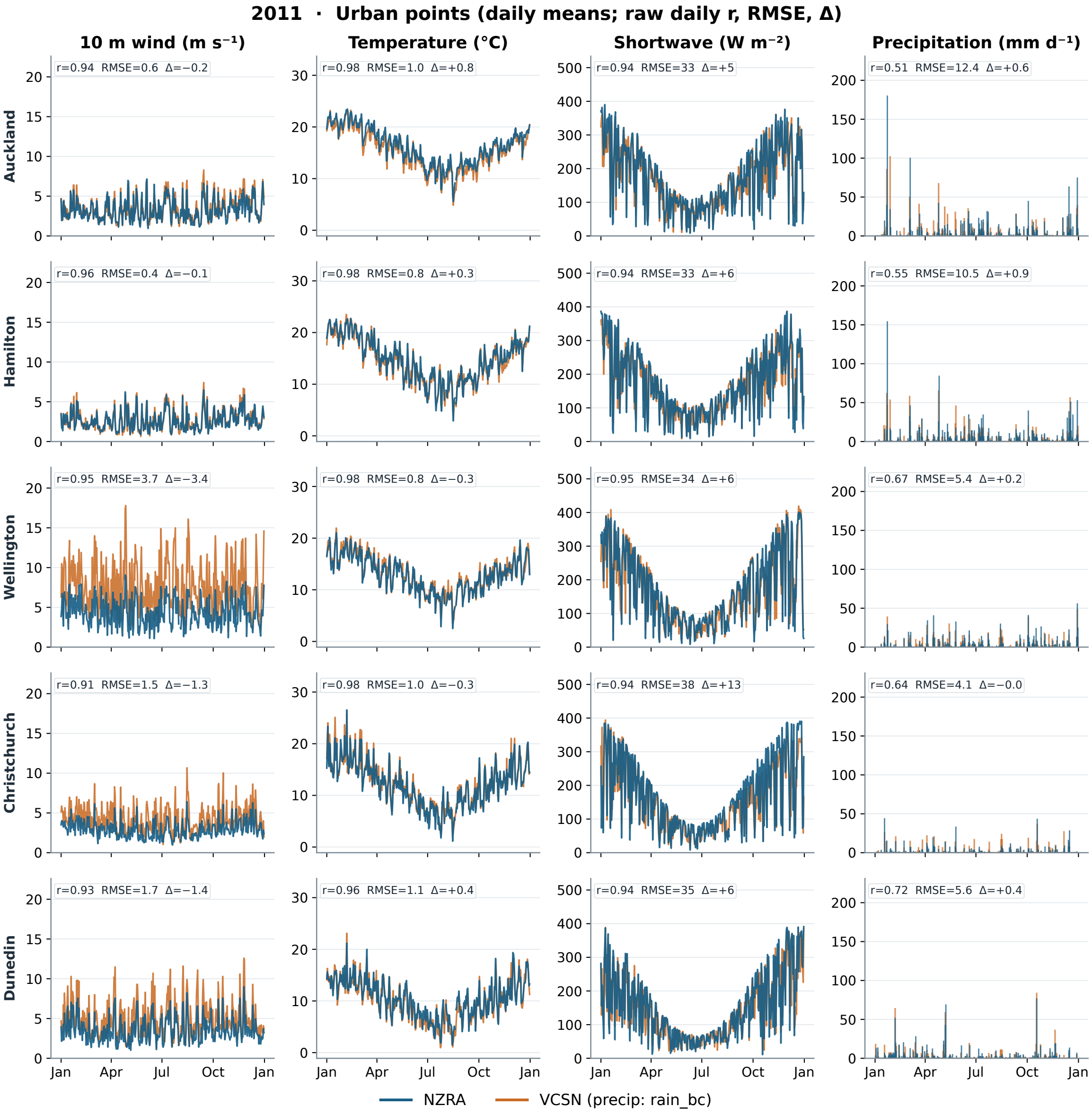


**Figure S7:** Raw daily NZRA and VCSN 10-m wind speed, air temperature, downward shortwave radiation and bias-corrected precipitation at selected urban diagnostic points during 2011. Annotations report raw daily Pearson correlation ($r$), RMSE and mean NZRA-minus-VCSN difference ($\Delta$). These locations provide a stronger low-elevation benchmark than the high-elevation points because the VCSN station network is denser near populated areas; values remain gridded estimates rather than direct station observations.

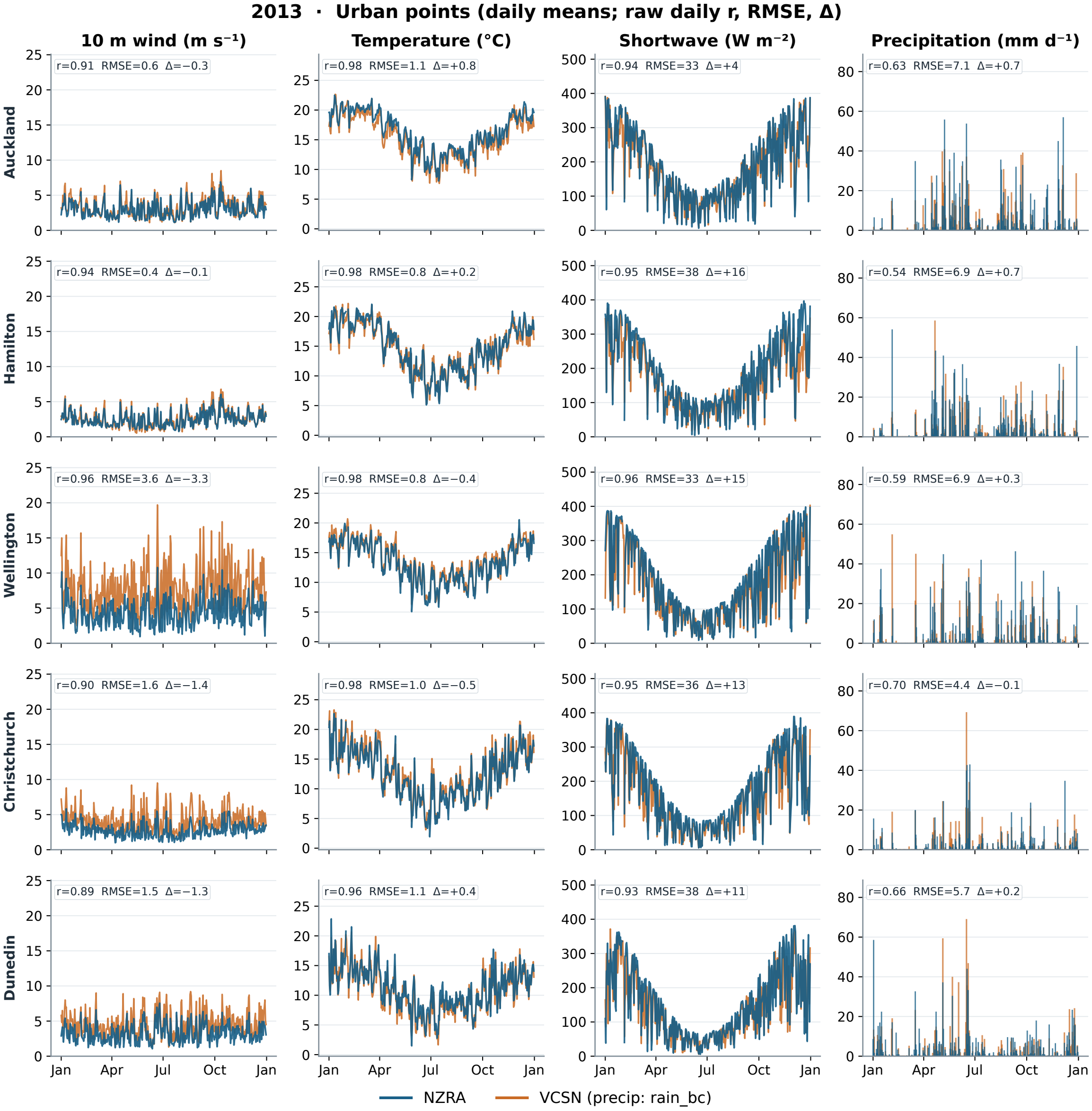


**Figure S8:** As Supplementary Figure S7, but for 2013. Daily values are shown without temporal smoothing.

## 2. Resource climatology and operating conditions

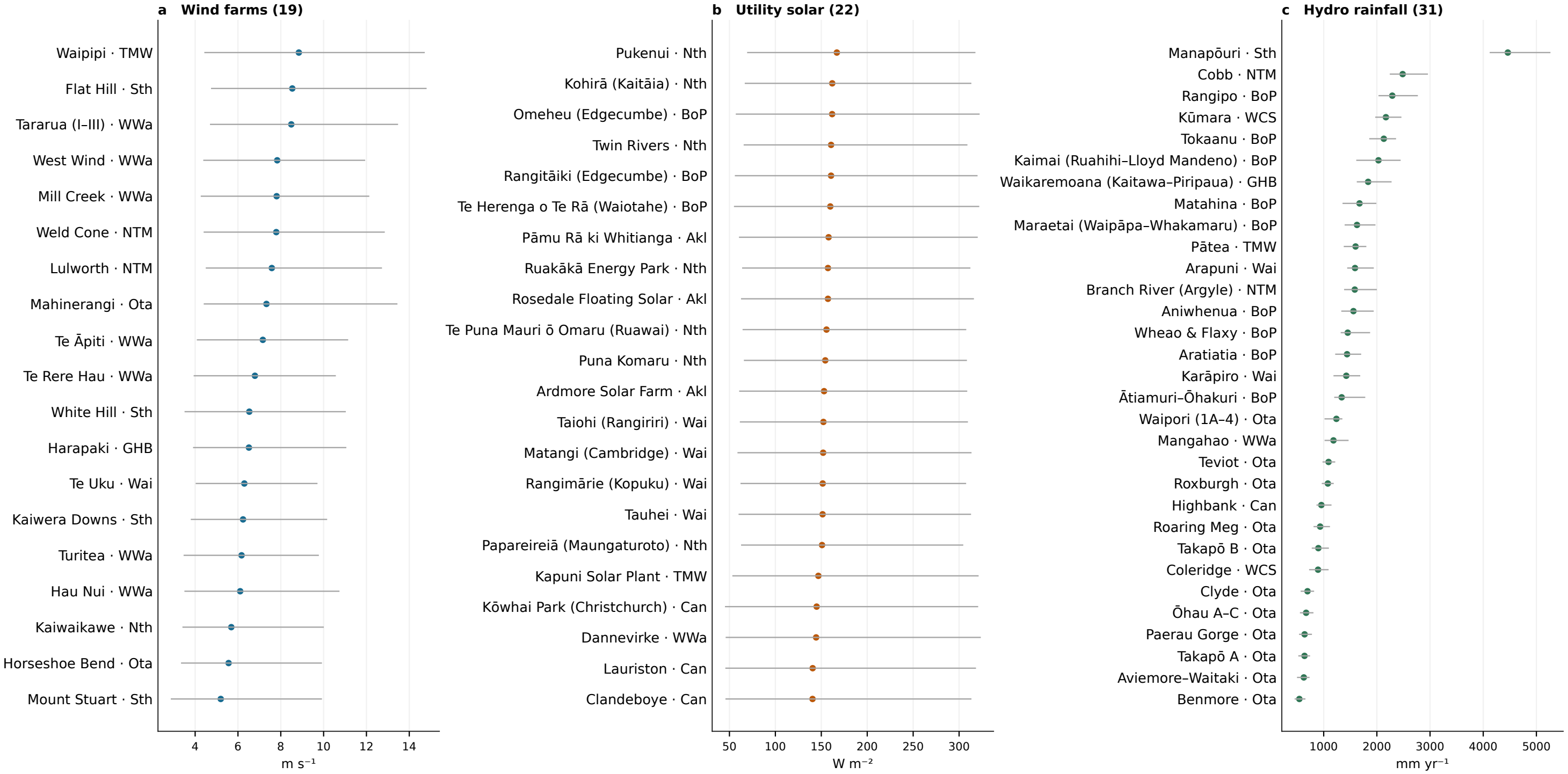


**Figure S9:** Resources at 19 operating wind farms, 22 utility-scale solar farms and 31 hydroelectric schemes, ordered by their median within each panel. Points mark the median and lines span the 10th to 90th percentiles of daily 100-m wind speed, daily mean irradiance or July–June rainfall totals (based on the 20 complete July–June years available for hydro sites). Labels give the site name and reporting-region code (Figure 3 of the main text). Region codes are Nth (Northland), Akl (Auckland), Wai (Waikato), BoP (Bay of Plenty–Central Plateau), GHB (Gisborne–Hawke's Bay), TMW (Taranaki–Manawatū–Whanganui), WWa (Wellington–Wairarapa), NTM (Nelson–Tasman–Marlborough), WCS (West-central South Island), Can (Canterbury), Ota (Otago) and Sth (Southland–Fiordland).

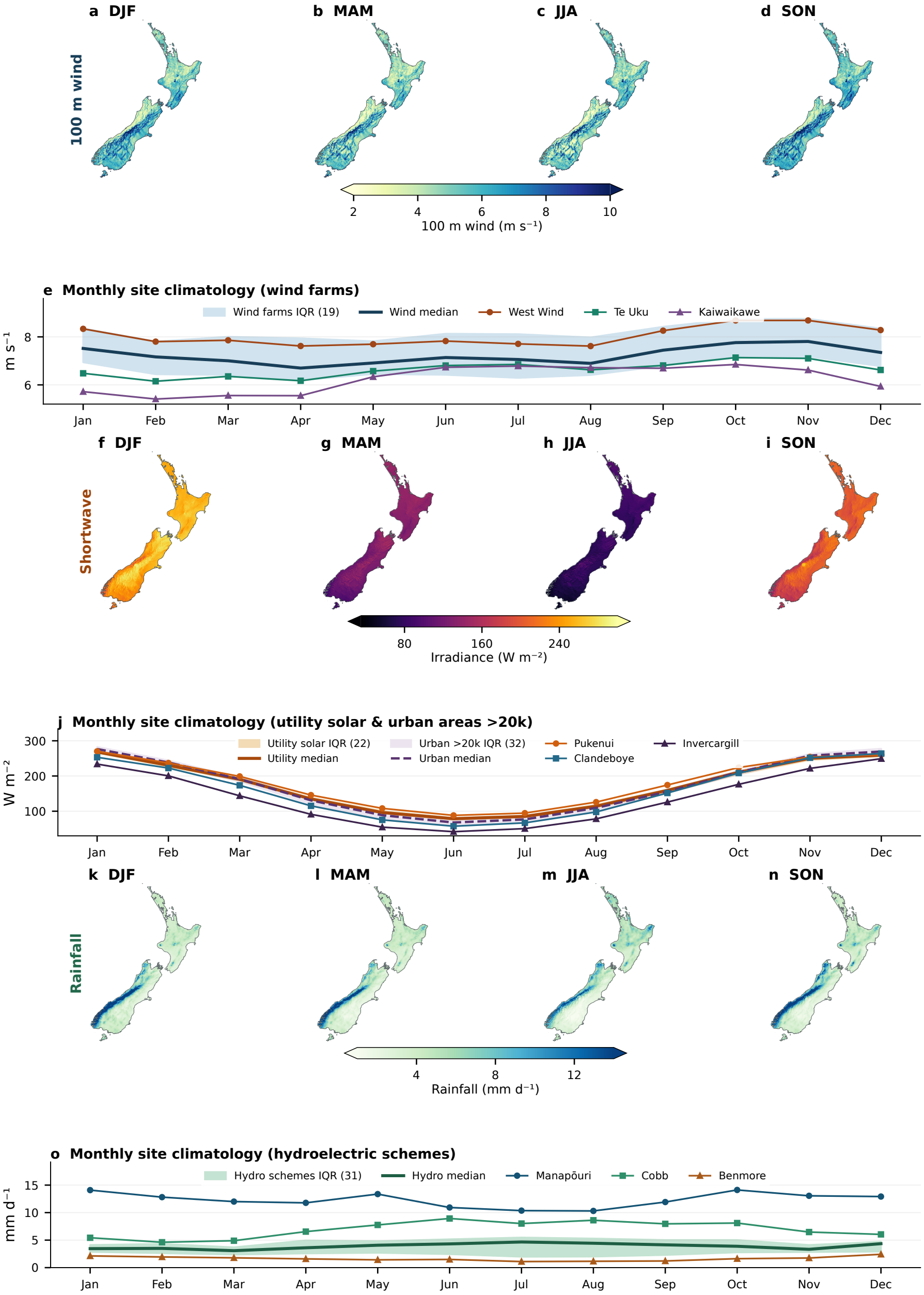


**Figure S10:** Seasonal climatology and monthly site cycles of 100-m wind speed, daily downward shortwave irradiance and daily rainfall over 1990–2018. (a–d) Seasonal mean 100-m wind speed and (e) monthly climatology across 19 operating wind farms (median and interquartile range, highlighting West Wind, Te Uku and Kaiwaikawe). (f–i) Seasonal mean 24-hour downward shortwave irradiance (including night-time zeros) and (j) monthly climatology across 22 utility-scale solar farms and 32 New Zealand urban areas with populations above 20,000 (highlighting Pukenui, Clandeboye and Invercargill). (k–n) Seasonal mean daily rainfall and (o) monthly climatology across 31 hydroelectric schemes (highlighting Manapōuri, Cobb and Benmore).

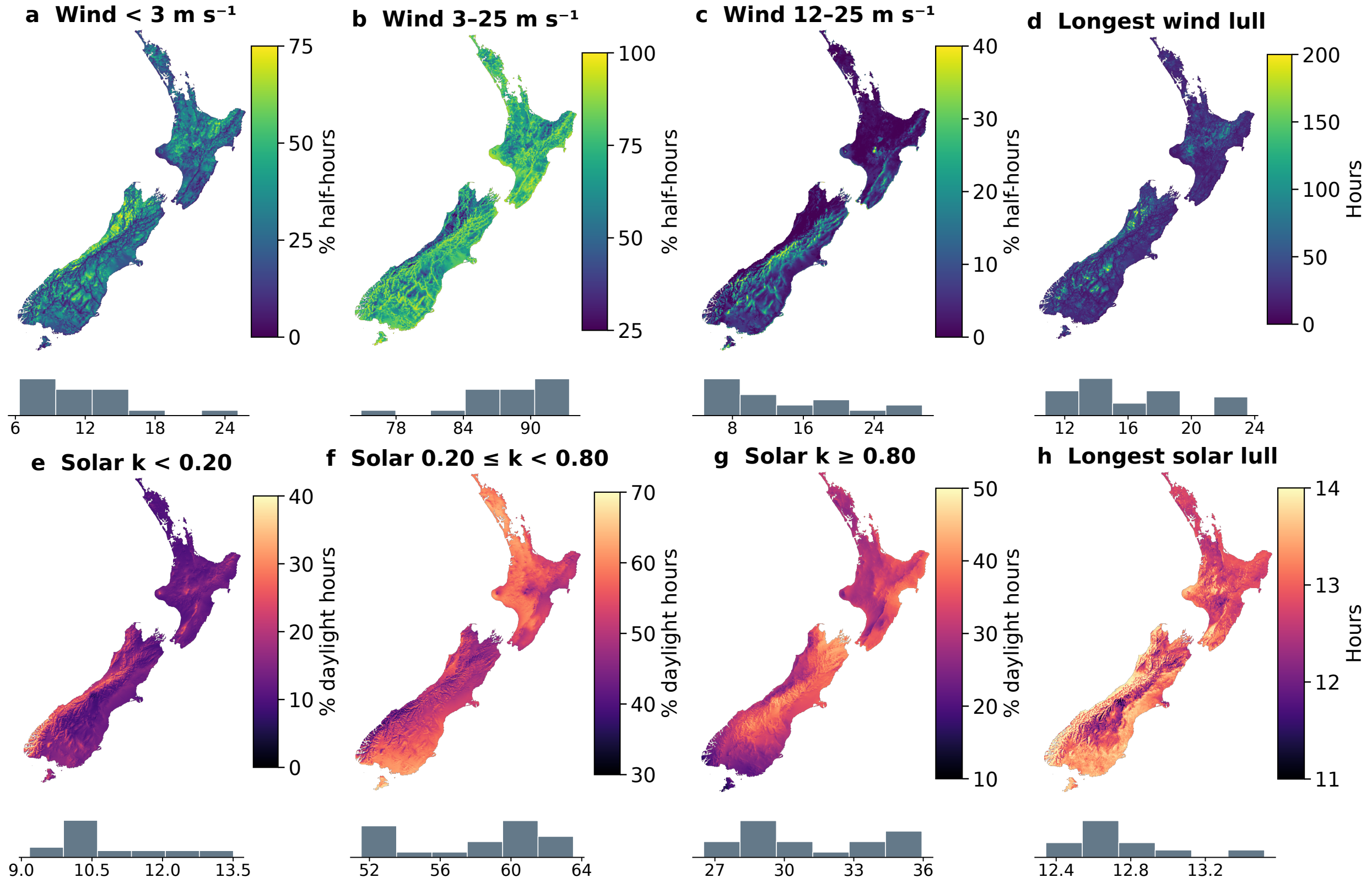


**Figure S11:** Wind and solar operating conditions over 1990–2018. (a–c) Percentage of half-hours with 100-m wind speed below 3, between 3 and 25, and between 12 and 25 $\mathrm{m\,s^{-1}}$, respectively. (e–g) Percentage of daylight hours with $k_c = G/G_{99} < 0.20$, $0.20 \leq k_c < 0.80$, and $k_c \geq 0.80$, respectively. (d, h) Mean annual longest wind and solar lulls, in hours. Wind lulls are uninterrupted runs of half-hours below 3 $\mathrm{m\,s^{-1}}$; solar lulls are within-day runs of daylight hours with $k_c < 0.20$. Daylight hours are counted when the local near-clear-sky reference reaches 100 $\mathrm{W\,m^{-2}}$. The histograms show the distribution of each mapped quantity at 19 operating wind farms or 22 utility-scale solar farms.

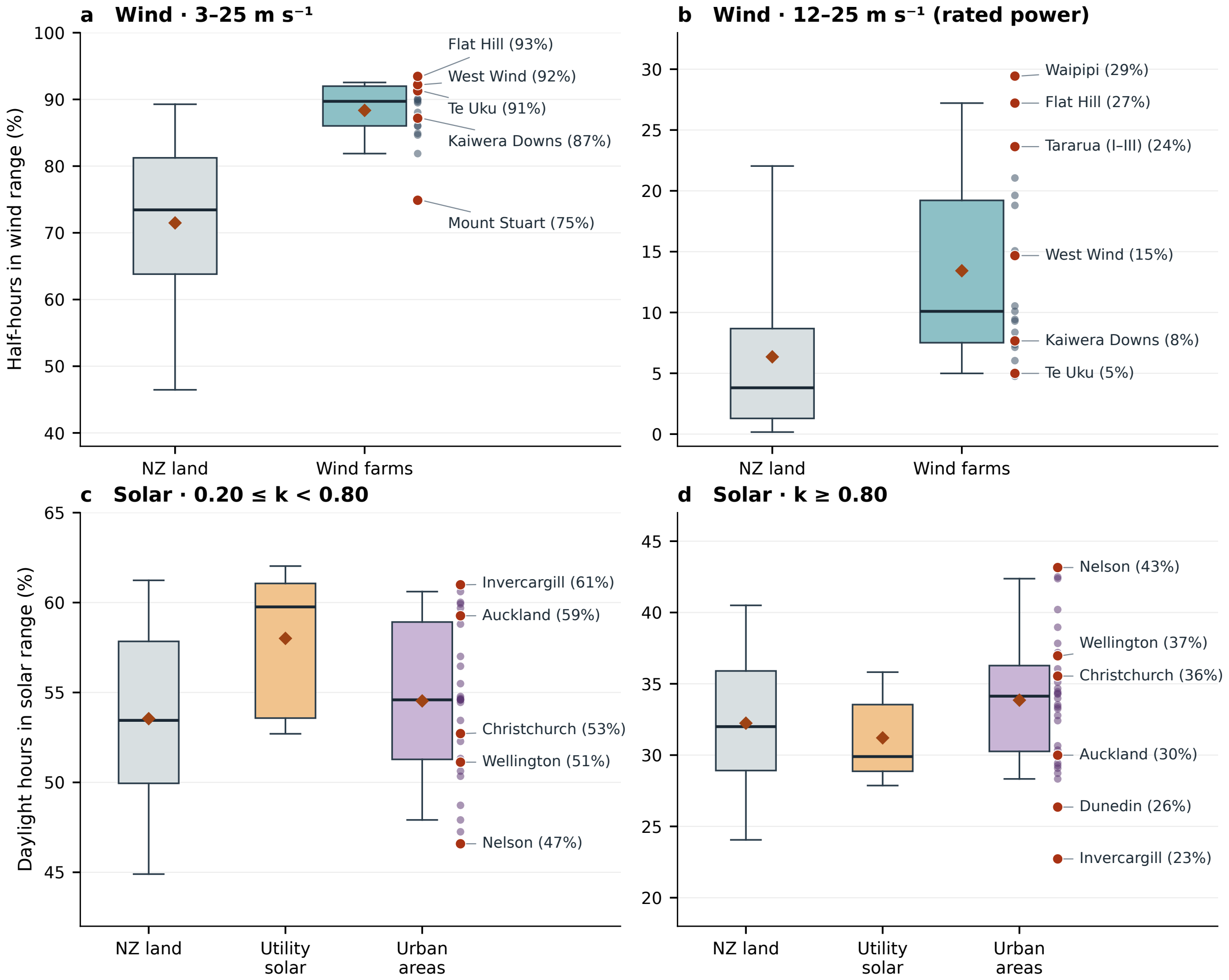


**Figure S12:** Spatial distributions of (a) wind half-hours in the 3–25 $\mathrm{m\,s^{-1}}$ operating range, (b) wind half-hours in the 12–25 $\mathrm{m\,s^{-1}}$ rated-power range, (c) daylight hours with intermediate irradiance ($0.20 \leq G/G_{99} < 0.80$) and (d) daylight hours with near-clear irradiance ($G/G_{99} \geq 0.80$). Panels use tailored vertical scales to highlight contrasts across all NZRA land pixels, 19 operating wind farms, 22 utility-scale solar farms and 32 New Zealand urban areas with populations above 20,000. Boxes show the interquartile range and median, diamonds show the mean, whiskers span the 5th to 95th percentiles, and labelled points mark selected wind farms and urban centres.

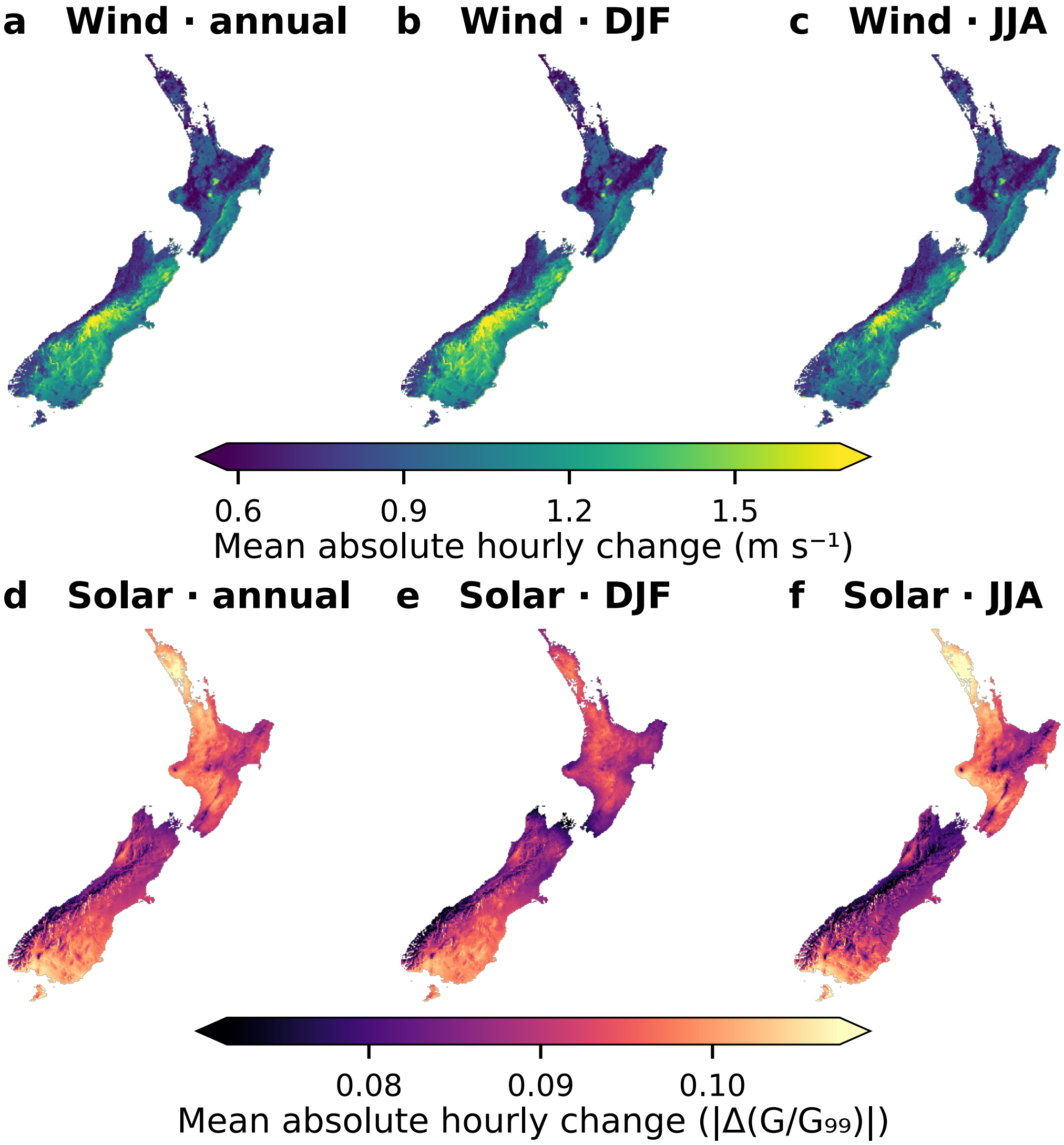


**Figure S13:** Hour-to-hour variability of wind and solar resources. (a–c) Mean absolute change in 100-m wind speed between consecutive hours for the full year, summer (DJF) and winter (JJA). (d–f) As (a–c), but for the absolute change in the irradiance ratio $G/G_{99}$ between consecutive daylight hours; night-time and missing hours are not bridged.

## 3. Resource droughts

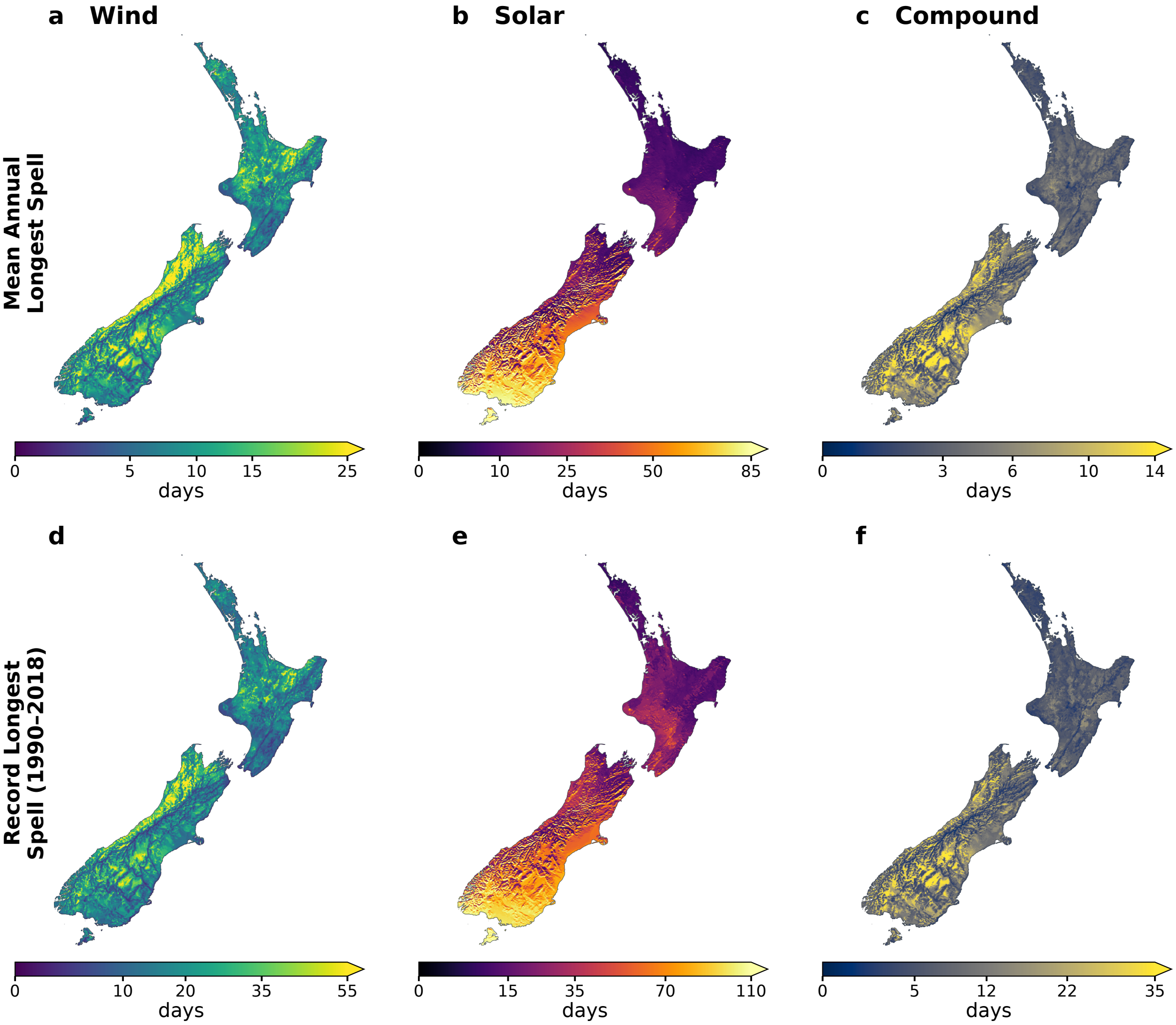



**Figure S14:** Duration of wind, solar and compound droughts across New Zealand, 1990–2018. (a–c) Mean annual longest uninterrupted drought spell (days) at each 1.5-km land cell, where annual spells end at the end of each calendar year. (d–f) Longest uninterrupted drought spell over the full 29-year record (days), where spells may span calendar years; missing days end spells in both rows. Droughts are defined using the fixed annual thresholds ($T_W = 3.81\ \mathrm{m\,s^{-1}}$, $T_S = 89.0\ \mathrm{W\,m^{-2}}$). Colour bars use a nonlinear power-law scaling ($\gamma = 0.66$) to preserve contrast at shorter durations and are capped at 25, 85 and 14 days in (a–c) and at 55, 110 and 35 days in (d–f), respectively (triangles mark cells exceeding the upper limit; full-record grid-cell maxima reach 378 days for wind, 151 days for solar and 106 days for compound drought). Seasonal drought frequency and Land-versus-Sites distributions of mean annual longest spells are shown in Figure 5 of the main text.

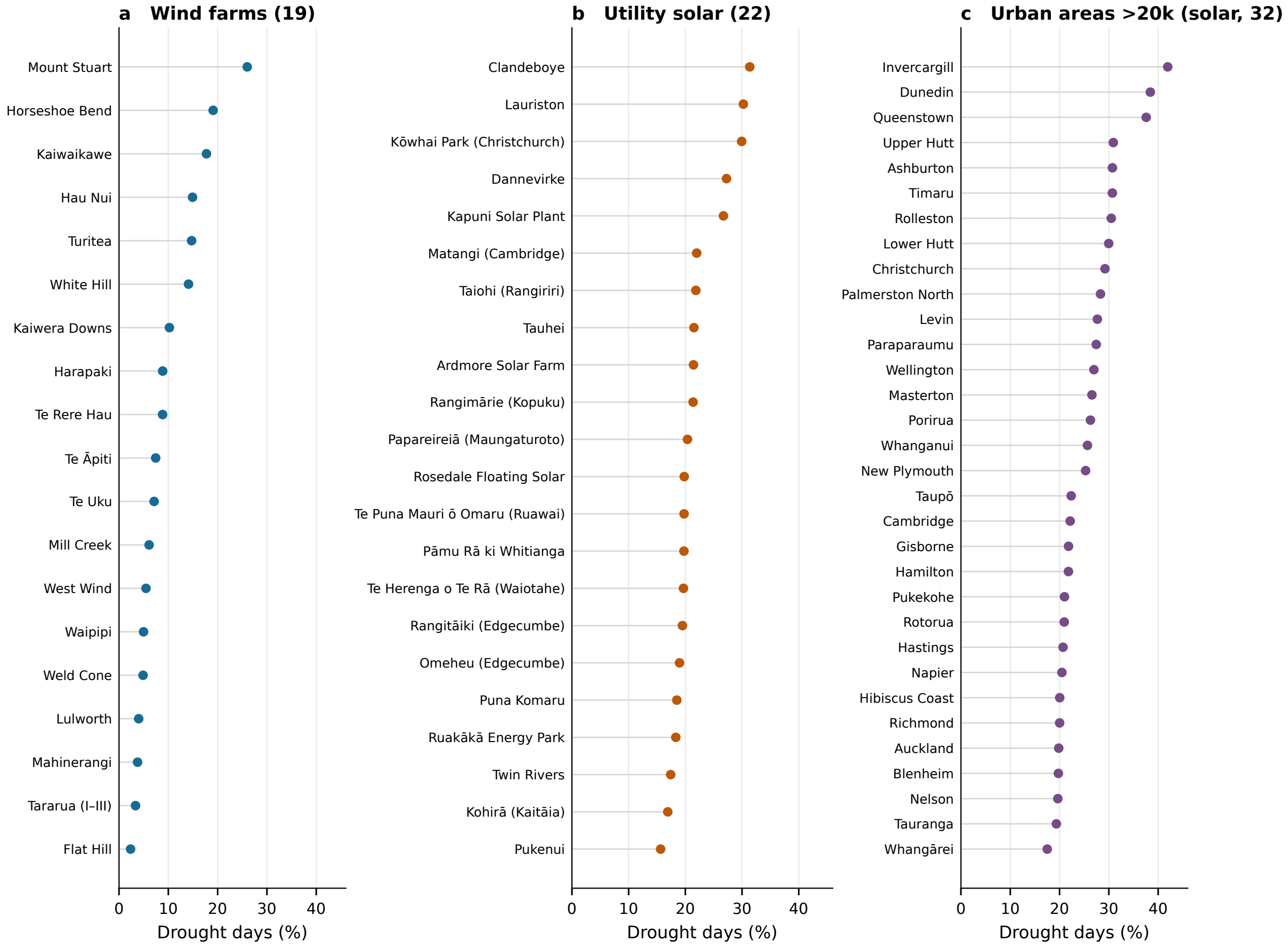


**Figure S15:** Annual wind- and solar-drought frequency at the NZRA extraction cell for (a) 19 operating wind farms, (b) 22 utility-scale solar farms and (c) all 32 New Zealand urban areas with populations above 20,000, 1990–2018. Each point shows the percentage of valid days with 100-m wind speed below 3.811 $m\,s^{-1}$ or daily mean irradiance below 89.04 $W\,m^{-2}$. All panels share the same percentage scale.

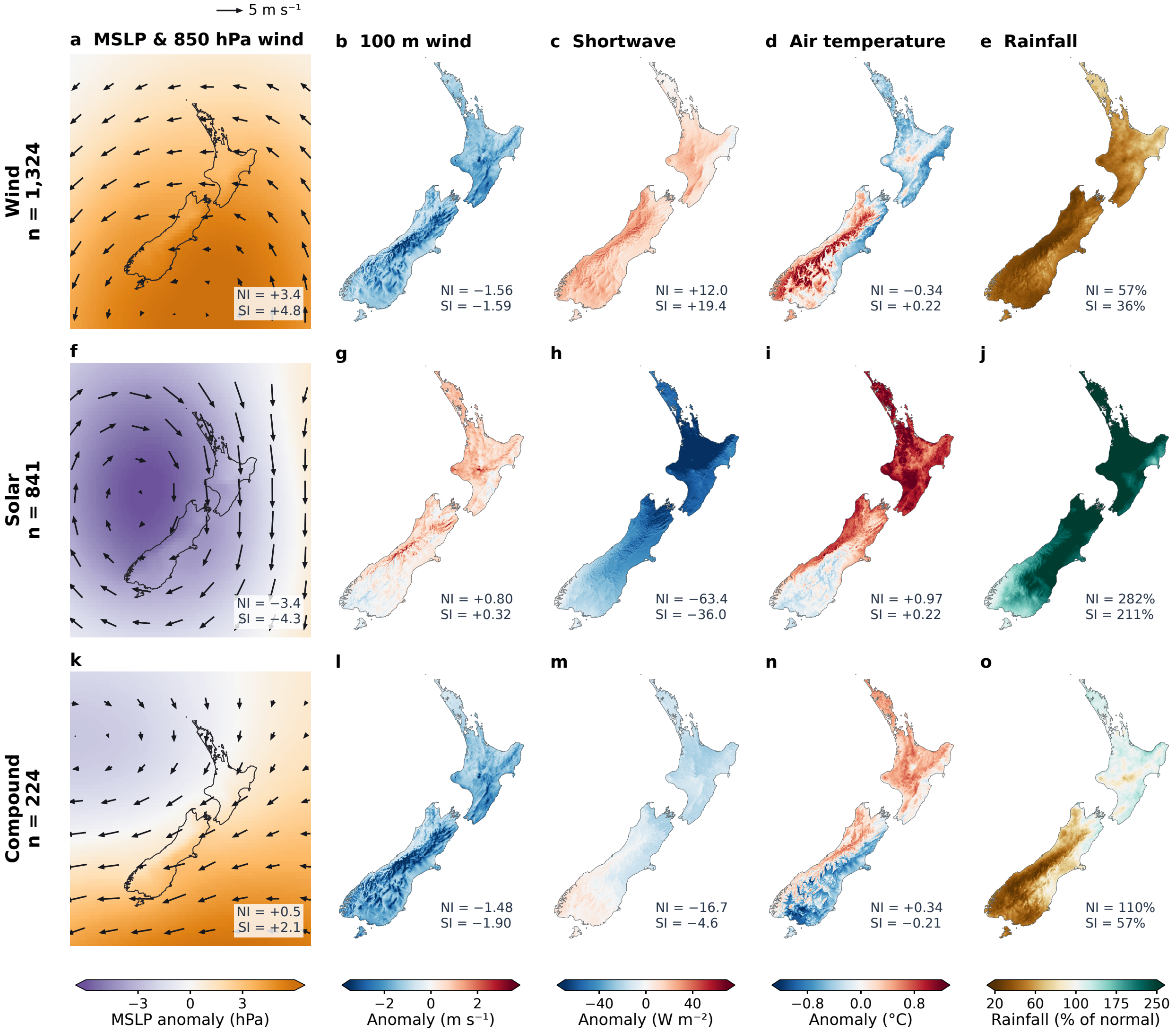


**Figure S16:** As Figure 7 of the main text, but averaged across all widespread drought episodes over the full year for wind ($n = 1{,}324$), solar ($n = 841$) and compound ($n = 224$) droughts. The final column shows rainfall as a percentage of the calendar-month normal. Inset values show North Island (NI) and South Island (SI) averages.

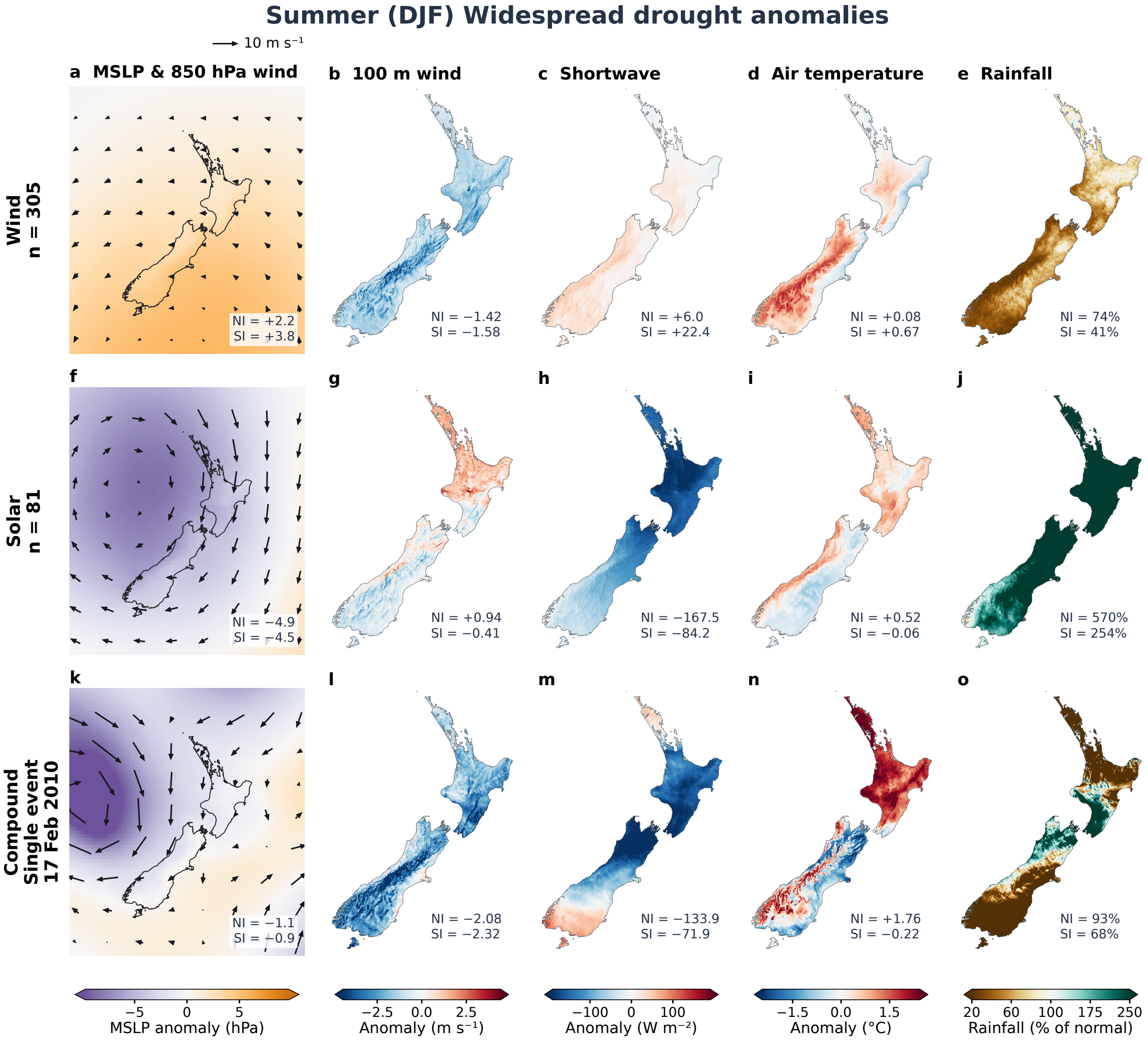



**Figure S17:** As Supplementary Figure S16, but for summer (DJF) episodes: wind ($n = 305$), solar ($n = 81$) and compound ($n = 1$, 17 February 2010).

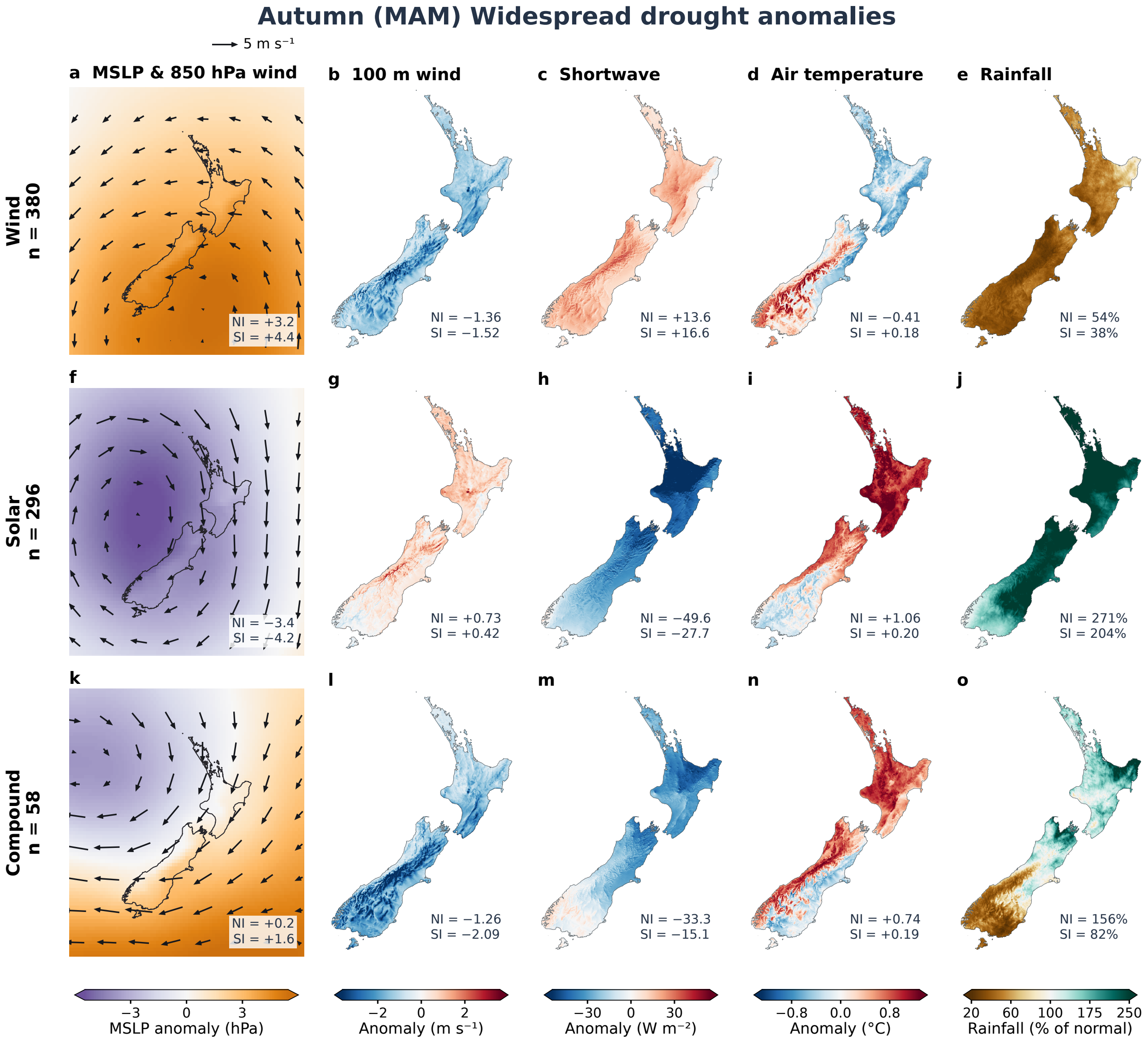


**Figure S18:** As Supplementary Figure S16, but for autumn (MAM) episodes: wind ($n = 380$), solar ($n = 296$) and compound ($n = 58$).

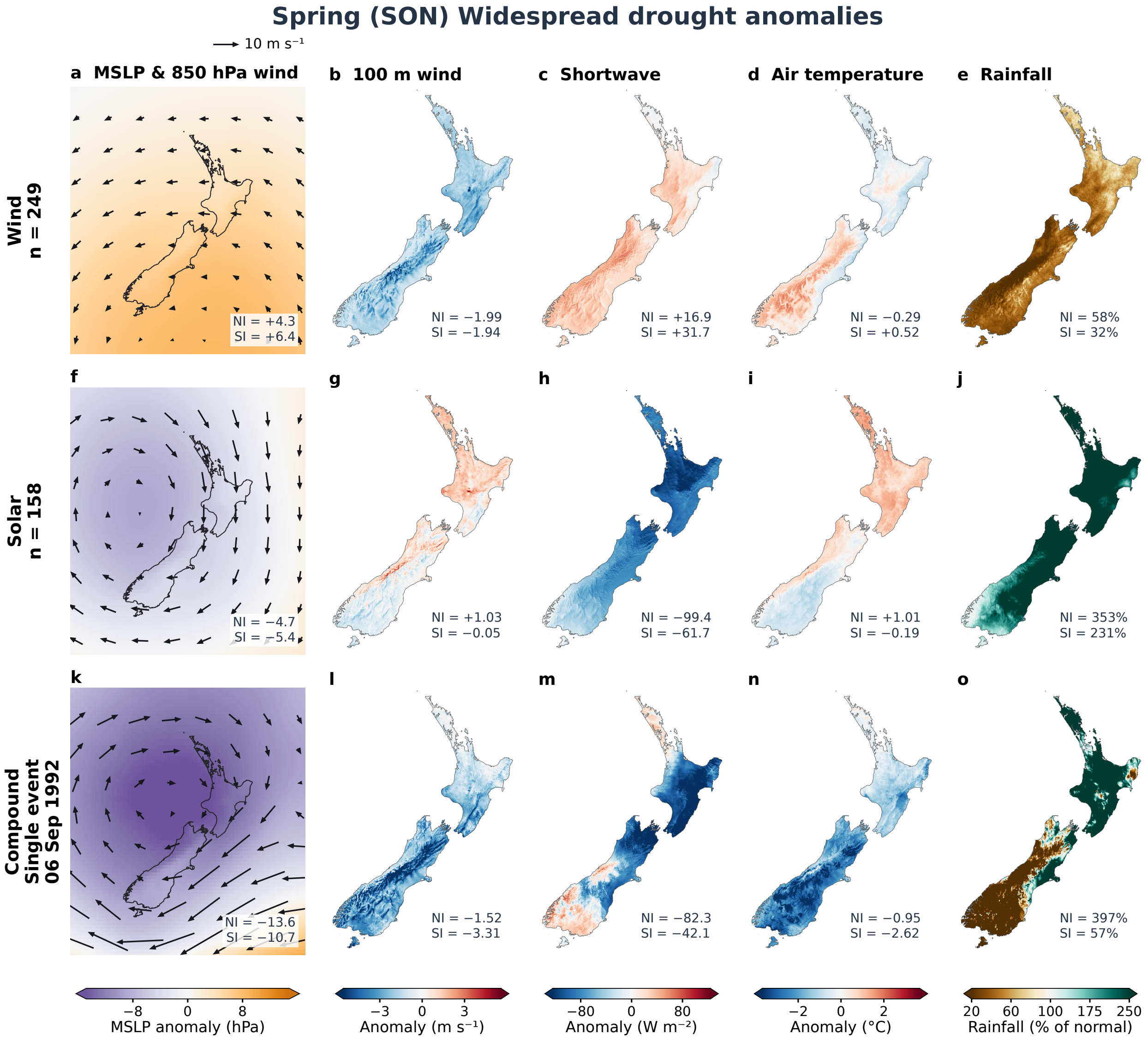


**Figure S19:** As Supplementary Figure S16, but for spring (SON) episodes: wind ($n = 249$), solar ($n = 158$) and compound ($n = 1$, 6 September 1992).

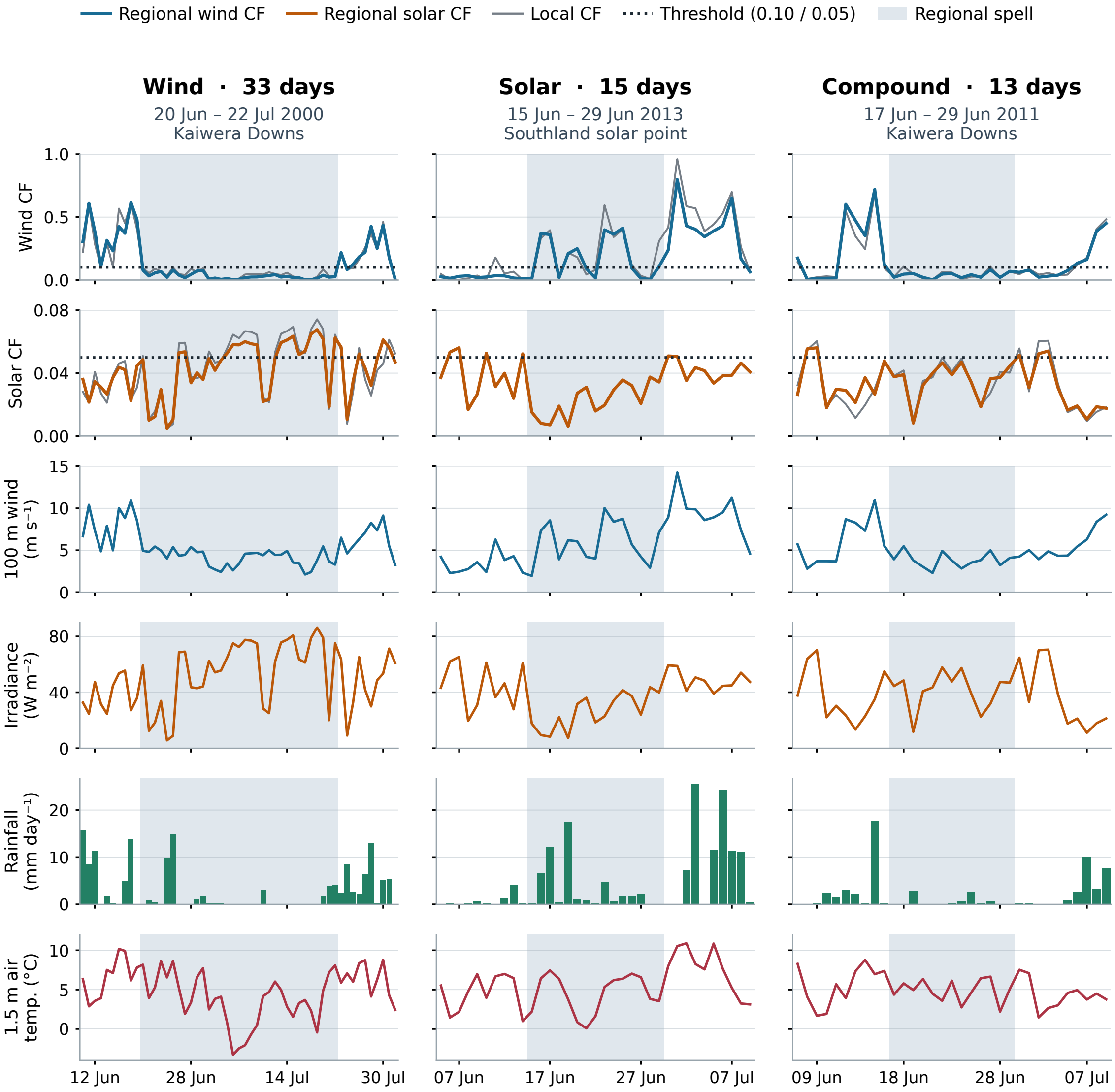


**Figure S20:** Modelled potential output and daily weather in Southland, 1990–2018. Shading marks the spell with the largest cumulative capacity-factor (CF) shortfall for each type across all operating regions. Spells last at least three consecutive days below the dotted regional thresholds (wind CF $< 0.10$, solar CF $< 0.05$). Compound spells meet both criteria each day and sum both shortfalls. All three occurred in operating region OIR-05, which differs from reporting region R12. Regional wind CF combines Kaiwera Downs and White Hill by installed capacity. Regional solar CF uses the Southland distributed solar point. Grey curves and the lower four rows show the named NZRA cell, using the Kaiwera Downs connection point or the Southland solar point. The local and regional solar curves coincide in the middle column. CFs use a reference turbine with cut-in, rated and cut-out speeds of 3, 12 and 25 $\mathrm{m\,s^{-1}}$ and a solar performance ratio of 0.86. Dates are in NZST.

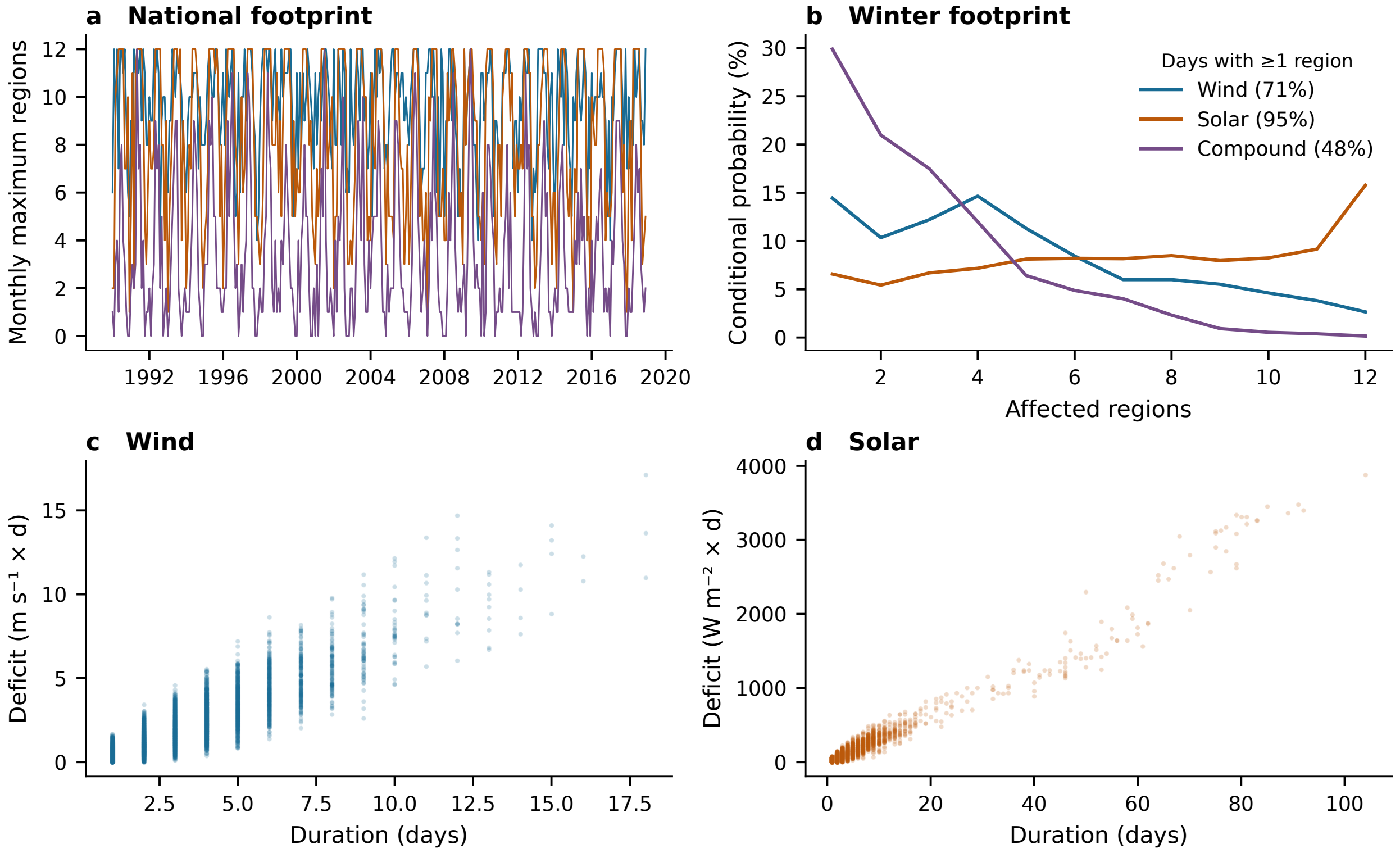


**Figure S21:** Spatial extent and persistence of regional droughts. (a) Monthly maximum number of the 12 reporting regions simultaneously in wind, solar or compound drought. (b) Distribution of the number of regions affected on winter (JJA) drought days, among days with at least one region in drought. (c) Duration and cumulative wind-speed deficit below the wind threshold for regional wind-drought events. (d) As (c), but for solar-drought events and the cumulative radiation deficit. Compound events are not assigned a single cumulative deficit because wind speed and radiation have different physical units.

## 4. Regional dependence

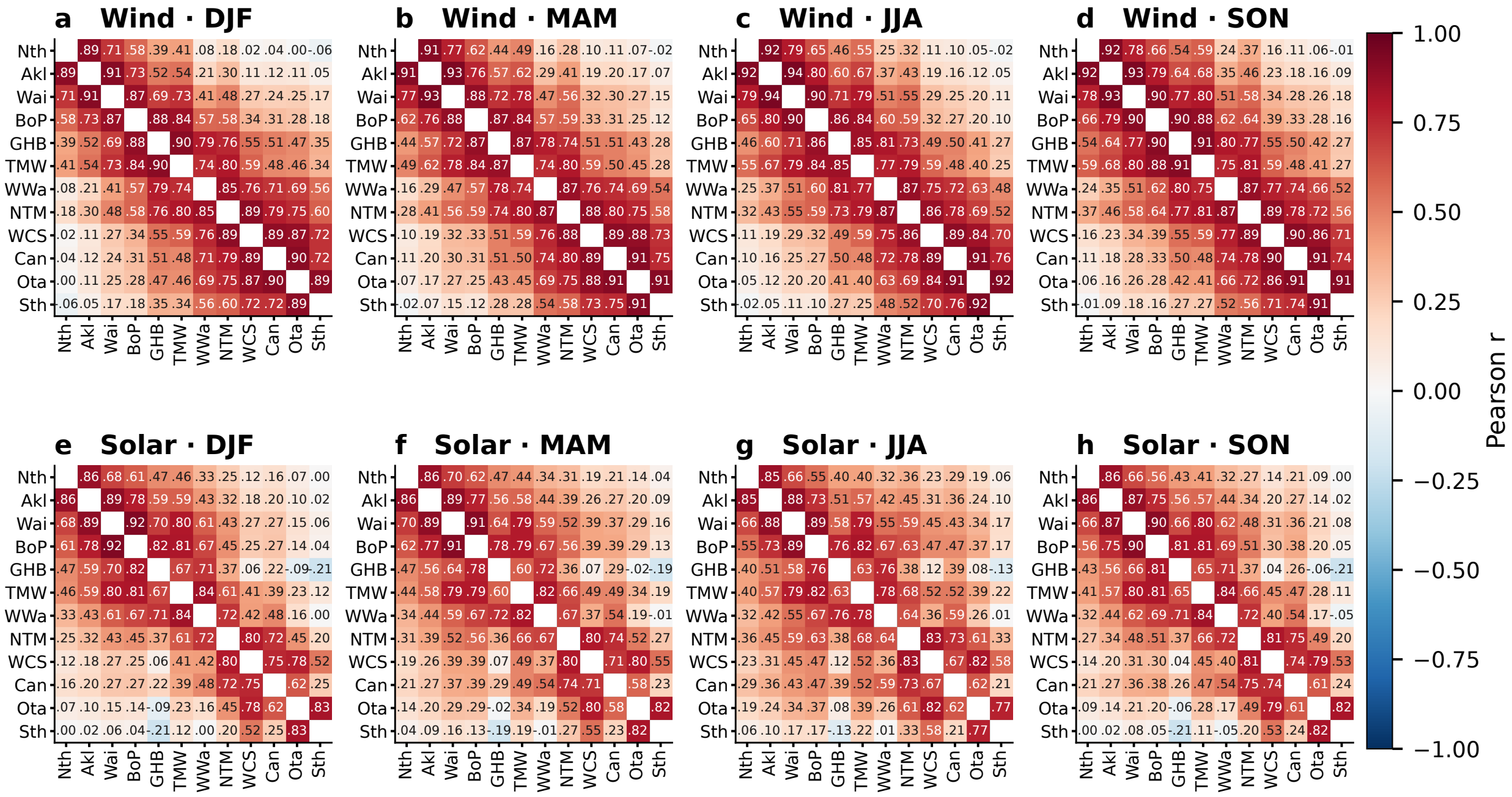


**Figure S22:** Seasonal correlations between regional resource anomalies. Pearson correlations of daily regional (a–d) wind and (e–h) solar anomalies in DJF, MAM, JJA and SON, after removing the calendar-month climatology and a linear trend from each regional series. Figure 9 of the main text gives the corresponding annual values.



\end{document}